\documentclass[aps,prl,10pt,twocolumn,superscriptaddress,floatfix]{revtex4-2}
\usepackage{amsmath,amssymb,amsthm,bm,braket,graphicx}
\usepackage{xcolor,tikz}
\usepackage{CJKutf8}
\usepackage[colorlinks=true,linkcolor=black,citecolor=blue,urlcolor=blue]{hyperref}
\newcommand{\cG}{\mathcal G}
\newcommand{\cI}{\mathcal I}

\newcommand{\eps}{\varepsilon}
\newcommand{\norm}[1]{\lVert#1\rVert}
\newcommand{\prlhead}[1]{\par\indent\textit{#1}---\ignorespaces}
\newtheoremstyle{prlrunin}{4pt}{4pt}{\normalfont}{\parindent}{\itshape}{---}{0pt}{}
\theoremstyle{prlrunin}

\makeatletter
\renewenvironment{proof}[1][\proofname]{\par\pushQED{\qed}\normalfont
  \topsep4\p@\@plus2\p@\relax
  \trivlist\item[\hskip\parindent\itshape #1---]\ignorespaces
}{\popQED\endtrivlist\@endpefalse}
\makeatother
\newtheorem{theorem}{Theorem}
\newtheorem{definition}{Definition}
\newtheorem{lemma}{Lemma}
\newtheorem{corollary}{Corollary}
\begin{document}
\begin{CJK*}{UTF8}{gbsn}

\title{No General Classical Escape from Exponentially Small Gaps in Quantum Annealing}
\author{Xianjue Zhao (赵贤觉)}
\affiliation{International Center for Quantum Materials, School of Physics, Peking University, Beijing 100871, China}
\author{Fangcheng Wang (王方成)}
\affiliation{State Key Laboratory for Artificial Microstructure and Mesoscopic Physics, Frontier Science Center for Nano-optoelectronics, School of Physics, Peking University, Beijing 100871, China}
\author{Biao Wu (吴飙)}
\email{wubiao@pku.edu.cn}
\affiliation{International Center for Quantum Materials, School of Physics, Peking University, Beijing 100871, China}
\affiliation{Wilczek Quantum Center, Shanghai Institute for Advanced Studies, University of Science and Technology of China, Shanghai 201315, China}
\affiliation{Hefei National Laboratory, Hefei 230088, China}
\date{\today}
\begin{abstract}
An exponentially small energy gap can obstruct quantum annealing. Can such instances be solved efficiently by classical algorithms? 
We study quantum annealing for the maximum independent
set (MIS) problem using the standard Rydberg encoding.
We identify a class of graphs for which the minimum
energy gap is exponentially small and we show that no deterministic polynomial-time
algorithm can find the MIS within this class unless
$\mathsf{NP}=\mathsf{RP}$.
These results hold even when the maximum degree of
the graphs is restricted to eight.
Furthermore, we show that recognizing whether a given graph belongs
to this class is itself \textsf{coNP}-hard.
We also identify a subclass with super-exponentially
small gaps for which the classical hardness persists,
as well as special subclasses that admit polynomial-time
classical MIS algorithms. Our results show that switching to classical algorithms is therefore not a general remedy for exponentially small annealing gaps.
\end{abstract}
\maketitle
\end{CJK*}

\prlhead{Introduction}
Quantum annealing (QA) provides a quantum approach
to combinatorial optimization by exploiting quantum
fluctuations~\cite{KadowakiNishimori1998,Farhi2000,
Farhi2001,DasChakrabarti2008}.
The solution of an optimization problem is encoded
in the ground state of a quantum Hamiltonian.
The adiabatic theorem ensures that, along a smooth
and gapped Hamiltonian path, sufficiently slow
evolution from an easily prepared ground state
approaches the desired ground state
~\cite{Farhi2000,Farhi2001,Jansen2007,AlbashLidar2018}.
The minimum energy gap along the path is therefore
a key quantity governing the annealing time
~\cite{RolandCerf2002,AlbashLidar2018}.  Exponentially small gaps can arise from first-order quantum phase transitions or from avoided crossings between states associated with competing optimal and suboptimal configurations, whose energies respond differently to the transverse field~\cite{Sachdev2011,Jorg2008,YoungKnysh2010,Laumann2012,Amin2008,AminChoi2009,Altshuler2010,Knysh2016}. 
Although some of these spectral bottlenecks can be circumvented
by more elaborate control strategies
~\cite{FarhiPaths2011,Choi2011,DicksonAmin2011,
DicksonAmin2012,Muthukrishnan2016,Zhou2020,Schiffer2024},
QA remains widely used on quantum hardware because
of its relatively simple controls, and the minimum
gap remains an important measure of adiabatic difficulty
~\cite{Johnson2011,Boixo2014,Denchev2016,Ronnow2014,Abbas2024}.

A prominent example is the maximum independent set (MIS) problem on Rydberg atom arrays. The decision version of MIS is \textsf{NP}-complete, even on unit-disk graphs~\cite{Karp1972,Clark1990}. The Rydberg blockade naturally implements the independence constraint by suppressing simultaneous excitation of adjacent vertices. Advances in programmable arrays have made this a promising platform for quantum optimization~\cite{Lukin2001,Urban2009,Gaetan2009,Saffman2010,Labuhn2016,Endres2016,Bernien2017,BrowaeysLahaye2020,Ebadi2021,Scholl2021,Pichler2018}. With experimentally accessible controls, adiabatic sweeps of the Rabi frequency and detuning remain a central approach to solving MIS, including problems encoded through auxiliary atoms~\cite{Byun2022,Kim2022,Nguyen2023,Lanthaler2023,Ebadi2022,Zhao2025}. Exponentially and super-exponentially small gaps
have been found in Rydberg-based optimization.
Remarkably, some of these spectral bottlenecks
arise from highly structured instances, such as
chains of diamonds~\cite{Schiffer2024}, or even
from the encoding of classically trivial
problems~\cite{Bombieri2025}.
Similar observations have been made in other
quantum optimization models, where the underlying
structure can be exploited by classical
algorithms~\cite{Muthukrishnan2016,Mandra2018}.

Classical benchmarks have further demonstrated
that many experimentally relevant MIS instances
can be solved efficiently in practice
~\cite{Serret2020,Andrist2023}.
These observations motivate the search for harder
native instances and hybrid methods that combine
classical graph reductions with quantum
optimization~\cite{Cazals2026,Schuetz2025,
Schuetz2026,Jeong2025}.
This raises a natural question: can all instances
with exponentially small annealing gaps be
efficiently solved by classical algorithms?

In this Letter, we give a negative answer for the above question in the QA for the MIS problem using the standard Rydberg encoding. For standard annealing controls, we identify a class
of graphs $\cG_{\rm Exp}(b,k_0)$ with a unique MIS
and exponentially many suboptimal maximal independent
sets, where the integers $b\geq2$ and $k_0\geq1$
characterize the graph structure. We prove that its minimum gap is exponentially small
or smaller when the edge interaction strengths exceed a size-independent threshold. For the subclass $\cG_{\rm Exp}(3,1)$, we show that no deterministic polynomial-time algorithm can find the MIS unless $\mathsf{NP}=\mathsf{RP}$. This equality would give randomized polynomial-time algorithms with one-sided error for all \textsf{NP}-complete problems, contrary to the widely held conjecture $\mathsf{NP}\ne\mathsf{RP}$~\cite{AroraBarak2009}. Our result holds even when the maximum degree of the input graphs is restricted to eight. Furthermore, we show that deciding whether a given
graph belongs to $\cG_{\rm Exp}(b,k_0)$ is \textsf{coNP}-hard
for $b\geq3$ and $k_0\geq1$. We also construct a subclass with super-exponentially small gaps for which the classical hardness persists, and identify special subclasses with polynomial-time classical MIS algorithms.

\prlhead{Hamiltonian and exponential-gap graphs}
Let $G=(V,E)$ be a simple undirected graph with
$n=|V|$. An independent set is a subset of vertices
containing no edge. Its maximum possible size is
$\alpha(G)$. Each vertex represents a two-level system,
with occupation operator $n_i=\ket{1}_i\bra{1}$ and
Pauli operator $\sigma_i^x$.

Inspired by the Rydberg-atom Hamiltonian~\cite{Pichler2018,Ebadi2022,Schiffer2024}, we consider
a similar quantum annealer described by
\begin{equation}
 H(t)=\frac{\Omega(t)}{2}\sum_i\sigma_i^x
 -\delta(t)\sum_i n_i
 +\sum_{\{i,j\}\in E}V_{ij}n_i n_j,
 \label{eq:physical}
\end{equation}
where $V_{ij}>0$ is the interaction strength between
vertices $i$ and $j$. Here we do not assume that the Hamiltonian of arbitrary graphs can be realized by Rydberg atom arrays in two dimensions. The annealing controls are
continuous and satisfy
\begin{equation}
\begin{gathered}
 \Omega(0)=\Omega(T)=0,\qquad
 \Omega(t)>0\quad (0<t<T),\\
 \delta(0)<0,\qquad \delta(T)>0.
\end{gathered}
\label{eq:schedule}
\end{equation}
The initial ground state is $\ket{0}^{\otimes n}$.
If $V_{ij}>\delta(T)$ for every edge, the ground
states of the final Hamiltonian correspond to the
MISs of $G$.

For the graphs considered below, we show that an
exponentially small gap occurs at positive detuning
$\delta>0$ and weak driving $\Omega/\delta\ll1$.
Taking the detuning as the energy unit and reversing
the sign of the transverse field by a unitary
transformation, we consider the dimensionless
Hamiltonian
\begin{equation}
 H_U(\eps)=-\sum_i n_i
 +\sum_{\{i,j\}\in E}U_{ij}n_i n_j
 -\eps\sum_i\sigma_i^x,
 \label{eq:HU}
\end{equation}
where $U_{ij}=V_{ij}/\delta$ and
$\eps=\Omega/(2\delta)$.
We define the minimum gap as
\begin{equation}
 \Delta_{\min}=\min_{\eps\geq0}
 \left[E_1(\eps)-E_0(\eps)\right],
 \label{eq:gap}
\end{equation}
where $E_0(\eps)$ and $E_1(\eps)$ are the two
lowest eigenvalues of $H_U(\eps)$.

\begin{definition}[Graph class $\cG_{\rm Exp}$]
\label{def:exp}
Fix integers $b\geq2$ and $k_0\geq1$.
Let $G=(V,E)$ have a unique MIS $A$ of size $M$,
and let $B=V\setminus A$.
Denote by $G[B]$ the subgraph induced by $B$
and by $K_m$ the complete graph on $m$ vertices.
We say that $G$ belongs to $\cG_{\rm Exp}(b,k_0)$
if $G[B]$ consists of $r$ disjoint cliques:
\begin{equation}
 G[B]=\bigsqcup_{i=1}^{r}K_{m_i},\qquad
 2\leq m_i\leq b,\quad 1\leq M-r\leq k_0.
 \label{eq:blocks}
\end{equation}
Here $b$ bounds the size of each clique, and $k_0$
bounds the difference between the MIS size and
the number of cliques.
\end{definition}

The total number of vertices is $
n=M+\sum_{i=1}^{r}m_i,$
which satisfies
$
 3M-2k_0\leq n\leq (b+1)M.
$
Thus, for fixed $b$ and $k_0$, both $M$ and $r$ scale linearly with $n$.

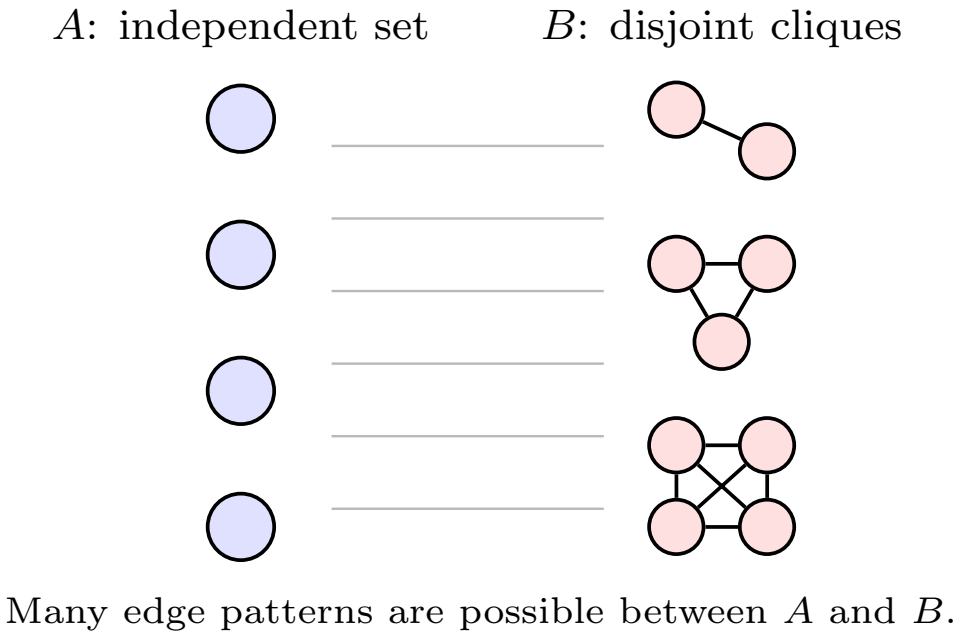
\begin{figure}[t]
\centering
\begin{tikzpicture}[
    x=1cm,y=1cm,
    scale=1.2,
    line width=0.7pt,
    every node/.style={font=\footnotesize},
    av/.style={circle,draw,minimum size=4.4mm,
               inner sep=0pt,fill=blue!12},
    bv/.style={circle,draw,minimum size=3.6mm,
               inner sep=0pt,fill=red!12}
]

\node at (0,1.65) {$A$: independent set};
\foreach \y in {1.15,0.40,-0.35,-1.10}{
    \node[av] at (0,\y) {};
}

\node at (2.65,1.65) {$B$: disjoint cliques};

\node[bv] (b1a) at (2.40,1.20) {};
\node[bv] (b1b) at (2.90,0.97) {};
\draw (b1a)--(b1b);

\node[bv] (b2a) at (2.40,0.35) {};
\node[bv] (b2b) at (2.90,0.35) {};
\node[bv] (b2c) at (2.65,-0.08) {};
\draw (b2a)--(b2b)--(b2c)--(b2a);

\node[bv] (b3a) at (2.40,-0.65) {};
\node[bv] (b3b) at (2.90,-0.65) {};
\node[bv] (b3c) at (2.40,-1.10) {};
\node[bv] (b3d) at (2.90,-1.10) {};
\draw (b3a)--(b3b)--(b3d)--(b3c)--(b3a);
\draw (b3a)--(b3d) (b3b)--(b3c);

\foreach \y in {1.00,0.60,0.20,-0.20,-0.60,-1.00}{
    \draw[gray!55,line width=0.45pt]
    (0.50,\y)--(2.00,\y);
}

\node[font=\scriptsize] at (1.325,-1.58)
{Many edge patterns are possible between $A$ and $B$.};

\end{tikzpicture}
\caption{Graph structure of $\cG_{\rm Exp}(b,k_0)$.
$A$ is a set of scattered vertices with no edges connecting them, and $B$
is a disjoint union of cliques.
The gray lines schematically represent edges between
$A$ and $B$, whose pattern is unrestricted except
for the requirement that $A$ be the unique MIS of the resulted graph.}
\label{fig:family}
\end{figure}

The edges between $A$ and $B$ are unrestricted except for the uniqueness of $A$ (Fig.~\ref{fig:family}). Equivalently, if $A$ is independent, its uniqueness as an MIS is expressed by
\begin{equation}
 |N_A(S)|\ge |S|+1\quad (\varnothing\ne S\in\cI(B)),
 \label{eq:hall}
\end{equation}
where $\cI(B)$ is the collection of independent sets of $G[B]$ and $N_A(S)$ is the set of vertices in $A$ adjacent to $S$. Indeed, an independent set with $B$ part $S$ can have at most $M+|S|-|N_A(S)|$ vertices, and this bound is attained by adding all vertices of $A\setminus N_A(S)$.

Writing $k=M-r$, there are at least $2^{M-k}$ independent sets of size $M-k$ entirely in $B$. Every such set differs from $A$ on $2M-k$ vertices. Extending each by all compatible vertices of $A$ gives distinct suboptimal maximal independent sets. The following result holds uniformly over the allowed $A$--$B$ edges.
\begin{theorem}\label{thm:exp}
For fixed $b\geq2$ and $k_0\geq1$, there exist
positive constants $U_0$ and $\gamma$, independent
of $n$, such that for every sufficiently large graph
$G\in\cG_{\rm Exp}(b,k_0)$ satisfying
$\min_{\{i,j\}\in E}U_{ij}\geq U_0$,
the minimum energy gap satisfies
$
 \Delta_{\min}\leq e^{-\gamma n}.$
\end{theorem}

The above theorem states that the minimum gaps of
all sufficiently large graphs satisfying
Definition~\ref{def:exp} are bounded from above
by an exponentially decaying envelope.
Moreover, the proof shows that such a small gap
occurs at $\eps_*=\Theta(n^{-1/2})$.
The proof is given in the Supplemental Material (SM).

\prlhead{Classical hardness of $\cG_{\rm Exp}$}
We now ask whether an MIS can be found efficiently when the input graph is promised to belong to $\cG_{\rm Exp}$.

\begin{theorem}\label{thm:hard}
Unless $\mathsf{NP}=\mathsf{RP}$, there is no
deterministic polynomial-time algorithm for finding
the MIS of a graph promised to belong to
$\cG_{\rm Exp}(3,1)$.
This remains true even when the input graphs are
restricted to have maximum degree at most eight.
\end{theorem}

Since $\cG_{\rm Exp}(3,1)\subseteq
\cG_{\rm Exp}(b,k_0)$ for any $b\ge3$ and $k_0\ge1$,
the same result holds for these larger classes.

\begin{figure*}[t]
\centering
\begin{minipage}[t]{0.43\textwidth}\centering
\textbf{(a) Logical graph and consistency edges}
\par\smallskip

\begin{tikzpicture}[
 x=1cm,y=1cm,
 every node/.style={font=\scriptsize},
 v/.style={
   circle,draw,fill=gray!7,
   inner sep=0pt,minimum size=5.5mm
 },
 sel/.style={v,fill=blue!25}
]

\foreach \i/\x in {1/0,2/1.35,3/2.7}{
 \node[v] (t\i) at (\x,2.3) {$\tau_{\i}$};
 \node[v] (f\i) at (\x,1.35) {$f_{\i}$};
 \node[v] (e\i) at (\x,0.4) {$e_{\i}$};
 \draw (t\i)--(f\i)--(e\i);
}

\draw (t1)--(t2)--(t3)
      (t1) to[bend left=27] (t3);
\draw (e1)--(e2)--(e3)
      (e1) to[bend right=27] (e3);

\foreach \nd/\lab in {
 t1/\tau_1,f2/f_2,f3/f_3,e1/e_1
}{
 \node[sel] at (\nd) {$\lab$};
}

\node[align=center] at (1.35,-0.26)
 {Truth values $(1,0,0)$};

\begin{scope}[xshift=4.05cm]

 \node[v]   (a0) at (0,2.3)    {$v_1^0$};
 \node[sel] (a1) at (1.35,2.3) {$v_1^1$};

 \node[v]   (b0) at (0,1.35)    {$v_4^0$};
 \node[sel] (b1) at (1.35,1.35) {$v_4^1$};

 \node[v]   (c0) at (0,0.4)    {$v_7^0$};
 \node[sel] (c1) at (1.35,0.4) {$v_7^1$};

 \draw (a0)--(a1);
 \draw (b0)--(b1);
 \draw (c0)--(c1);

 \draw (a0)--(b1) (a1)--(b0);
 \draw (b0)--(c1) (b1)--(c0);

 \draw
  (b0)--(a1)
  (b0)--(b1)
  (b0)--(c1);

 \node[align=center] at (.675,-.26)
  {Three occurrences of $u$};

\end{scope}
\end{tikzpicture}
\end{minipage}\hfill
\begin{minipage}[t]{0.55\textwidth}\centering
\textbf{(b) Completion for two consecutive constraints}\par\smallskip
\begin{tikzpicture}[x=1cm,y=1cm,every node/.style={font=\scriptsize},
 av/.style={circle,draw,fill=blue!12,inner sep=0pt,minimum size=6mm},
 bv/.style={circle,draw,fill=red!12,inner sep=0pt,minimum size=4.8mm},
 fv/.style={circle,draw,fill=gray!8,inner sep=0pt,minimum size=4.8mm}]
\foreach \i/\x in {1/.1,2/2.65,3/5.15,4/7.7}{\node[av] (z\i) at (\x,2.4) {$Z_{\i}$};}
\foreach \i/\cx/\u/\v in {1/.1/1/2,2/1.375/1/2,3/2.65/1/2,4/5.15/3/4,5/6.425/3/4,6/7.7/3/4}{
 \node[bv] (p\i) at ({\cx-.28},.65) {$p_{\i}$};
 \node[bv] (q\i) at ({\cx+.28},.65) {$q_{\i}$};
 \node[fv] (f\i) at (\cx,-.03) {$f_{\i}$};
 \draw (p\i)--(q\i)--(f\i)--(p\i);
 \foreach \zz in {\u,\v}{\draw[gray!65,line width=.35pt] (z\zz)--(p\i) (z\zz)--(q\i);}}
\node[bv] (g1) at (3.62,1.44) {};
\node[bv] (g2) at (4.18,1.44) {};
\draw (g1)--(g2);\foreach \zz in {2,3}{\draw[gray!65] (z\zz)--(g1) (z\zz)--(g2);}
\node at (3.9,.94) {added $K_2$};
\node at (1.375,-.53) {positions 1--3};
\node at (6.425,-.53) {positions 4--6};
\end{tikzpicture}
\end{minipage}
\caption{(a) The nine-vertex graph of one constraint and the edges for three successive occurrences of the same variable. Blue vertices illustrate consistent selected values and the four-vertex independent set for a satisfied constraint. (b) The four $Z$ vertices, six explicitly labeled triangles $\{f_i,p_i,q_i\}$, and the added $K_2$ for two consecutive constraints. The $f_i$ are the vertices of (a); their old edges to $\tau_i,e_i$ and other value vertices remain but are omitted here, as are the original $\tau_i,e_i$ triangles. No two $Z$ vertices are adjacent. The drawing is a graph schematic, not a spatial embedding.}
\label{fig:local}
\end{figure*}
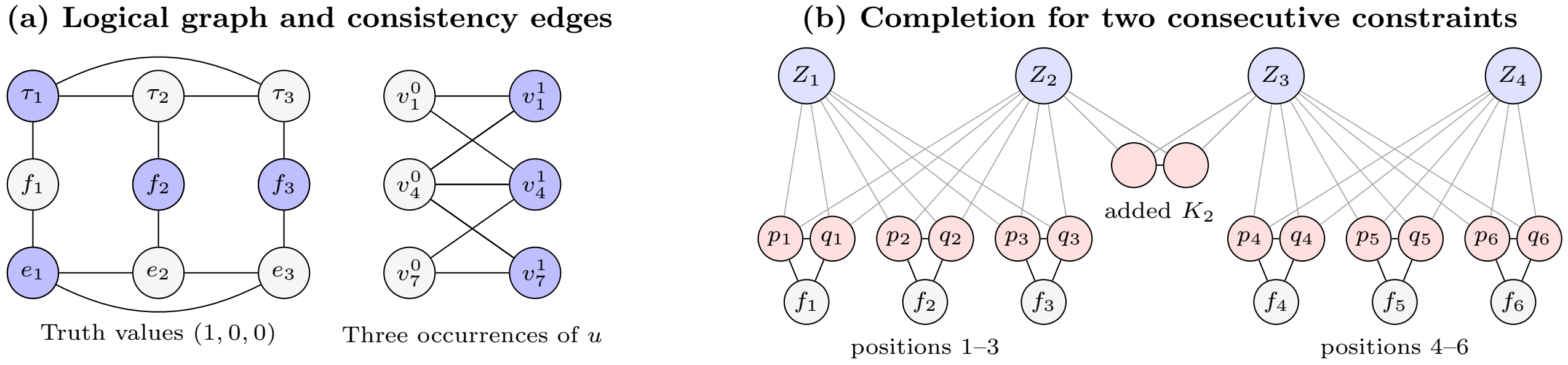

The proof uses two reductions. We first construct a graph in $\cG_{\rm Exp}(3,1)$ from a Boolean circuit with a unique satisfying input, without knowing that input. Lemmas~\ref{lem:constraints}--\ref{lem:bounded} describe the three steps of this construction (Fig.~\ref{fig:local}). We then use the Valiant--Vazirani (VV) theorem~\cite{ValiantVazirani1986} to relate the unique-solution problem to general satisfiability.

\begin{definition}[Boolean circuit]
A Boolean circuit~\cite{AroraBarak2009} is a finite list of \textsc{not}, \textsc{and}, and \textsc{or} operations on bits in $\{0,1\}$. Each operation (gate) uses free input bits $x_1,\ldots,x_d$ or outputs of earlier gates. The circuit has a designated output $F(x)$. A satisfying input is an assignment to the free bits for which $F(x)=1$. All other bits are then determined by the list of gates.
\end{definition}
A circuit built from \textsc{not}, \textsc{and}, and \textsc{or} can be written using only \textsc{nand} gates. For bits $u,v$, define $N(u,v)=1-uv$. Indeed,
$\neg u=N(u,u),$ $
 u\land v=N(N(u,v),N(u,v)),$ $
 u\lor v=N(N(u,u),N(v,v)).$

Each original gate is replaced by a constant number of \textsc{nand} gates, reusing intermediate outputs. The free inputs and the function $F$ are unchanged. For example, $F(x_1,x_2)=\neg x_1\land x_2$ is computed by $y_1=N(x_1,x_1)$, $y_2=N(y_1,x_2)$, and $y_3=N(y_2,y_2)$, with output $y_3$.

\begin{definition}[Exactly-one constraint]
A literal is a bit variable $u$ or its negation $\neg u=1-u$. An exactly-one constraint~\cite{Schaefer1978} $R(\ell_1,\ell_2,\ell_3)$ is the equation $\ell_1+\ell_2+\ell_3=1$. The three positions are counted separately even if a variable occurs more than once. A list $\Phi$ of such constraints is satisfied if a single assignment to all its variables satisfies every equation.
\end{definition}

\begin{lemma}[From a circuit to exactly-one constraints]
\label{lem:constraints}
Any Boolean circuit $F$ can be converted in polynomial
time into a list $\Phi$ of exactly-one constraints,
such that the satisfying inputs of $F$ are in
one-to-one correspondence with the satisfying
assignments of $\Phi$.
\end{lemma}

The point of Lemma~\ref{lem:constraints} is that the conversion preserves not only satisfiability but also the number of solutions. Each \textsc{nand} gate $y=N(u,v)$ is encoded by four exactly-one constraints involving four auxiliary bits. For each pair of input values $u,v$, these constraints uniquely fix the auxiliary bits and enforce $y=1-uv$. Applying this encoding gate by gate and requiring the final output to be one gives a unique extension of every satisfying input. The number of constraints grows only linearly with the circuit size.

\begin{lemma}[From constraints to a graph with bounded degree]
\label{lem:logic}
Given a list $\Phi$ of $t$ exactly-one constraints
in which every variable occurs, one can construct
in polynomial time a graph $\Gamma$ with $9t$ vertices
and maximum degree at most five.
Then $\alpha(\Gamma)\leq 4t$, with equality if and only
if $\Phi$ is satisfiable. In this case, the MISs
of $\Gamma$ are in one-to-one correspondence with the
satisfying assignments of $\Phi$.
\end{lemma}

Lemma~\ref{lem:logic} translates these constraints into an independent-set problem. The basic construction is shown in Fig.~\ref{fig:local}(a). At each literal position $i$, two adjacent vertices $v_i^0,v_i^1$ represent the two values of its variable. Edges between consecutive occurrences of the same variable enforce consistency when one value is selected at every occurrence. Denote the vertices corresponding to a true and a false literal by $\tau_i$ and $f_i$, respectively. Three $\tau_i$ vertices form a triangle for each constraint. Three additional vertices $e_i$ form another triangle, with $e_i$ adjacent to $f_i$.

Each constraint can contribute at most four vertices: three value vertices and one $e_i$. To attain four, the $\tau_i$ triangle allows at most one true literal, and the selected $e_i$ requires at least one true literal. For example, the constraint $R(\neg x_1,x_2,x_3)$ with input $(0,0,0)$ gives the independent set $\{\tau_1,f_2,f_3,e_1\}$ shown in Fig.~\ref{fig:local}(a). A set of size $4t$ must attain this bound at every constraint; consistency of the variable values then gives a satisfying assignment. The consecutive-occurrence connections are important for keeping the degree bounded.

\begin{lemma}[Construction of $\cG_{\rm Exp}(3,1)$]
\label{lem:bounded}
Given a list of $t\geq1$ exactly-one constraints,
one can construct in polynomial time a graph $G$
with $19t-2$ vertices and maximum degree at most eight.
If the constraints are satisfiable, $\alpha(G)=6t$,
and the MISs of $G$ are in one-to-one correspondence
with the satisfying assignments.
If the satisfying assignment is unique,
$G\in\cG_{\rm Exp}(3,1)$.
\end{lemma}

The graph $\Gamma$ encodes the circuit but need not have the structure in Definition~\ref{def:exp}. Lemma~\ref{lem:bounded} supplies this structure without changing the encoded solutions. As shown in Fig.~\ref{fig:local}(b), we complete each $f_i$ to a triangle with two new vertices $p_i,q_i$, and introduce $2t$ independent vertices $Z_1,\ldots,Z_{2t}$. The pair $(Z_{2j-1},Z_{2j})$ is joined to all six new vertices of constraint $j$, while the pair $(Z_{2j},Z_{2j+1})$ is joined to an additional $K_2$.

The key is that selecting fewer than $2t$ vertices of $Z$ gives an independent set of size at most $6t-1$, whereas selecting all of $Z$ together with a size-$4t$ independent set of $\Gamma$ gives $6t$. Thus, for satisfiable constraints, every MIS contains all of $Z$ and encodes a satisfying assignment. Removing such an MIS leaves $(5t-1)K_2\sqcup tK_3$, so the difference between the MIS size and the number of remaining cliques is exactly one. This construction also keeps the maximum degree at eight. The full proofs of Lemmas~\ref{lem:constraints}--\ref{lem:bounded} are given in the Appendix in the End Matter.

The preceding construction encodes circuits with a unique satisfying input. Why is this restriction sufficient to establish classical hardness? The unique satisfiability problem (\textsf{Unique-SAT}) asks whether a Boolean circuit is satisfiable under the promise that it has at most one satisfying input. The VV theorem shows that even under this promise, a deterministic polynomial-time algorithm for satisfiability would imply $\mathsf{NP}=\mathsf{RP}$. The difficulty of satisfiability thus does not require a large number of solutions. Random constraints can isolate a single solution with inverse-polynomial probability without introducing new solutions. This is why we can impose uniqueness in Definition~\ref{def:exp} without losing the conditional hardness result.

\prlhead{Valiant--Vazirani theorem~\cite{ValiantVazirani1986}}
For a Boolean circuit $F:\{0,1\}^d\to\{0,1\}$ with $d\geq1$,
let $
 S(F)=\{x\in\{0,1\}^d:F(x)=1\}
$
be its set of satisfying inputs.
There exists a randomized polynomial-time procedure
that constructs a circuit $F'$ with the same input
variables, satisfying
$
 S(F')\subseteq S(F).
$
Moreover,
$
 |S(F)|\geq1
 \ \Longrightarrow\
 \Pr\bigl(|S(F')|=1\bigr)\geq\frac{1}{8d}.
$
In particular, if $S(F)=\emptyset$, then
$S(F')=\emptyset$ with probability one.

\prlhead{Proof of Theorem~\ref{thm:hard}}
Suppose a deterministic polynomial-time MIS algorithm
exists for graphs in $\cG_{\rm Exp}(3,1)$ with maximum
degree at most eight.
Given a Boolean circuit $F$, construct $F'$ using
the Valiant--Vazirani theorem, and construct $G$
from $F'$ using
Lemmas~\ref{lem:constraints}--\ref{lem:bounded}.
Run the MIS algorithm with its polynomial time bound.
Accept if its output yields an input $x$ satisfying
$F(x)=1$; otherwise, reject.

If $S(F)=\emptyset$, the procedure never accepts.
If $S(F)\neq\emptyset$, then with probability at
least $1/(8d)$, $F'$ has a unique satisfying input
and $G$ belongs to the promised graph class.
In this case, the MIS algorithm returns the unique
MIS of $G$, from which a satisfying input of $F$
is recovered.
Repeating the procedure independently $O(d)$ times
and accepting if any trial succeeds gives an \textsf{RP}
algorithm for circuit satisfiability.
Hence $\mathsf{NP}=\mathsf{RP}$~\cite{AroraBarak2009}.
\hfill$\blacksquare$

\prlhead{Recognizing the graph class}
The preceding results concern MIS search when the input
graph is promised to belong to the graph class.
We now consider the problem of deciding whether an
arbitrary graph belongs to the class.

\begin{corollary}\label{cor:recognize}
For fixed $b\geq3$ and $k_0\geq1$, deciding whether
a graph belongs to $\cG_{\rm Exp}(b,k_0)$ is \textsf{coNP}-hard,
even for graphs with maximum degree at most eight.
\end{corollary}

\begin{proof}
Given an arbitrary Boolean circuit
$F:\{0,1\}^d\to\{0,1\}$, introduce a free bit $z$
and define
\begin{equation}
 Q(z,x)=
 \left(\neg z\land\bigwedge_{i=1}^{d}\neg x_i\right)
 \lor(z\land F(x)).
 \label{eq:default}
\end{equation}
For $z=0$, the only satisfying input is $x=0^d$,
whereas for $z=1$, $Q(1,x)=F(x)$. Hence
$
 S(Q)=\{(0,0^d)\}\cup\{(1,x):x\in S(F)\},
$
and therefore
$
 |S(Q)|=1+|S(F)|.
$

Apply Lemmas~\ref{lem:constraints}--\ref{lem:bounded}
to $Q$ to construct a graph $G_F$.
Since $Q$ is always satisfiable, the MISs of $G_F$
are in one-to-one correspondence with $S(Q)$.
Thus $G_F$ has exactly $1+|S(F)|$ MISs.

If $F$ is unsatisfiable, $G_F$ has a unique MIS
and belongs to $\cG_{\rm Exp}(3,1)$ by
Lemma~\ref{lem:bounded}.
If $F$ is satisfiable, $G_F$ has multiple MISs
and therefore does not belong to
$\cG_{\rm Exp}(b,k_0)$ for any $b,k_0$.
Consequently, for $b\geq3$ and $k_0\geq1$,
$
 S(F)=\emptyset
 \Longleftrightarrow
 G_F\in\cG_{\rm Exp}(b,k_0).
$
This gives a deterministic polynomial-time reduction
from \textsf{UNSAT}, a \textsf{coNP}-complete problem~\cite{AroraBarak2009}, to the recognition
problem. Since the constructed graph $G_F$ has maximum
degree at most eight by Lemma~\ref{lem:bounded},
recognizing $\cG_{\rm Exp}(b,k_0)$ is \textsf{coNP}-hard
even for graphs with maximum degree at most eight.
\end{proof}

In contrast, if the unique MIS $A$ is given,
membership can be checked in $O(n+|E|)$ time
by examining the connected components of
$G[V\setminus A]$ and checking the conditions
in Definition~\ref{def:exp}.

\prlhead{A super-exponential subclass}
The small-gap bound can be strengthened by imposing an additional condition on the structure of the MIS.

\begin{definition}[Graph class $\cG_{\rm SupExp}$]\label{def:super}
Let $G\in\cG_{\rm Exp}(b,k_0)$ with unique MIS $A$. Suppose there is a nonempty $Z\subseteq A$ such that every vertex adjacent to any vertex of $Z$ is adjacent to all of $Z$. Let $N(Z)$ denote this common neighbor set, and put $C=V\setminus(Z\cup N(Z))$. We require
\begin{equation}
 |Z|\ge4(b+1)|C|.
 \label{eq:superclass}
\end{equation}
We denote the graphs with this property by $\cG_{\rm SupExp}(b,k_0)$.
\end{definition}
Since $Z$ has no edges to $C$ and every vertex in $N(Z)$ is outside $A$, $\alpha(G[C])=M-|Z|$. Equation~\eqref{eq:superclass} and $M\le n\le(b+1)M$ therefore give $|Z|=\Theta(n)$. An independent set intersecting $Z$ cannot intersect $N(Z)$.
\begin{theorem}\label{thm:super}
For fixed $b,k_0$, the minimum gap of every sufficiently large graph in $\cG_{\rm SupExp}(b,k_0)$ satisfies
\begin{equation}
 \Delta_{\min}\le\exp[-\Omega(n\log n)]
\label{eq:superbound}
\end{equation}
when all edge penalties $U_{ij}$ exceed a size-independent threshold, and also at ideal blockade. If MIS search on the promised class $\cG_{\rm SupExp}(3,1)$ is possible in deterministic polynomial time, then $\mathsf{NP}=\mathsf{RP}$.
\end{theorem}
In this subclass, a macroscopically large set $Z$ must be emptied before its common neighbors can be occupied in the independent-set subspace. This creates a barrier with both width and height proportional to the system size. The SM proves the bound at $\eps_*=\Theta(n^{-1/2})$ and gives a construction that preserves the classical hardness.

\prlhead{Classically solvable subclasses}
The hardness result is a worst-case statement about the promised graph class. Some further restrictions permit efficient classical algorithms even though Theorem~\ref{thm:exp} still applies.

\begin{definition}[Pair-block subclass]\label{def:pairs}
The subclass $\cG_{\rm Exp}(2,k_0)$ consists of the graphs in Definition~\ref{def:exp} for which every component of $G[V\setminus A]$ is a $K_2$.
\end{definition}
\begin{theorem}\label{thm:easy}
For fixed $k_0$, the MIS of a graph promised to lie in $\cG_{\rm Exp}(2,k_0)$ can be found in $n^{O(k_0)}$ time.
\end{theorem}
In this case, guessing at most $k_0$ vertices of the MIS and propagating the resulting local constraints suffices to identify the MIS. The proof and algorithm are given in the SM.

\begin{definition}[King's lattice]\label{def:king}
Let $\cG_{\rm King}$ denote the class of induced subgraphs of the lattice on $\mathbb Z^2$ in which distinct sites $x,y$ are adjacent if $\|x-y\|_\infty=1$.
\end{definition}
The independent set decision problem is \textsf{NP}-complete on general induced subgraphs of the king's lattice~\cite{Mertzios2023}.
\begin{theorem}[King's lattice]\label{thm:king}
For fixed $b\ge2$ and $k_0\ge1$, the MIS of a graph promised to lie in $\cG_{\rm Exp}(b,k_0)\cap\cG_{\rm King}$ can be found in $n^{O(k_0)}$ time. In particular the complement of the MIS has at most $2k_0$ triangle components.
\end{theorem}
The geometry of this lattice constrains the number of neighbors of an MIS vertex and limits the number of larger cliques in its complement. In fact, the vertices of degree four differ from the unique MIS by at most $6k_0$ vertices. This gives a direct polynomial-time search algorithm, as proved in the SM.

\prlhead{Discussion}
We study the MIS problem and show that instances with a severe spectral bottleneck
for quantum annealing need not be classically easy. We have identified a class of graphs for which quantum
annealing encounters an exponentially small energy gap. Finding the MIS
within this class is also classically hard unless
$\mathsf{NP}=\mathsf{RP}$. These results hold even
when the maximum degree is restricted to eight.

Furthermore, we show that recognizing whether a given graph belongs
to our class is itself \textsf{coNP}-hard.
The spectral and classical difficulties are closely
related in our construction: the unknown MIS determines
both the solution to the optimization problem and the
partition underlying the small-gap theorem.

We also establish classical hardness for a subclass with
super-exponentially small gaps and identify two restrictions
under which MIS search becomes polynomial-time solvable: $b=2$
and graphs on the king's lattice.

Our spectral results concern adiabatic quantum
annealing and do not rule out efficient nonadiabatic
strategies. It would be interesting to identify stricter graph conditions for small gaps, particularly
those compatible with geometric locality, under which
the classical hardness persists.

\prlhead{Acknowledgments}
XJZ and BW are supported by the National Natural
Science Foundation of China (92365202, 12475011, and
11921005), the National Key R\&D Program of China
(2024YFA1409002), and the Shanghai Municipal Science and Technology Project (25LZ2601100).
FCW is supported by the National Science Foundation of China (Grant No. 123B2048).

\bibliographystyle{apsrev4-2}
\bibliography{ref}

@article{KadowakiNishimori1998,
  author  = {Kadowaki, Tadashi and Nishimori, Hidetoshi},
  title   = {Quantum annealing in the transverse {I}sing model},
  journal = {Phys. Rev. E},
  volume  = {58},
  pages   = {5355--5363},
  year    = {1998},
  doi     = {10.1103/PhysRevE.58.5355}
}

@article{Farhi2000,
  author        = {Farhi, Edward and Goldstone, Jeffrey and Gutmann, Sam and Sipser, Michael},
  title         = {Quantum Computation by Adiabatic Evolution},
  journal       = {arXiv e-prints},
  pages         = {arXiv:quant-ph/0001106},
  year          = {2000},
  eprint        = {quant-ph/0001106},
  archivePrefix = {arXiv}
}

@article{Farhi2001,
  author  = {Farhi, Edward and Goldstone, Jeffrey and Gutmann, Sam and Lapan, Joshua and Lundgren, Andrew and Preda, Daniel},
  title   = {A quantum adiabatic evolution algorithm applied to random instances of an {NP}-complete problem},
  journal = {Science},
  volume  = {292},
  pages   = {472--475},
  year    = {2001},
  doi     = {10.1126/science.1057726}
}

@article{DasChakrabarti2008,
  author  = {Das, Arnab and Chakrabarti, Bikas K.},
  title   = {Colloquium: Quantum annealing and analog quantum computation},
  journal = {Rev. Mod. Phys.},
  volume  = {80},
  pages   = {1061--1081},
  year    = {2008},
  doi     = {10.1103/RevModPhys.80.1061}
}

@article{RolandCerf2002,
  author  = {Roland, J{\'e}r{\'e}mie and Cerf, Nicolas J.},
  title   = {Quantum search by local adiabatic evolution},
  journal = {Phys. Rev. A},
  volume  = {65},
  pages   = {042308},
  year    = {2002},
  doi     = {10.1103/PhysRevA.65.042308}
}

@article{AlbashLidar2018,
  author  = {Albash, Tameem and Lidar, Daniel A.},
  title   = {Adiabatic quantum computation},
  journal = {Rev. Mod. Phys.},
  volume  = {90},
  pages   = {015002},
  year    = {2018},
  doi     = {10.1103/RevModPhys.90.015002}
}

@article{Johnson2011,
  author  = {Johnson, M. W. and Amin, M. H. S. and Gildert, S. and Lanting, T. and Hamze, F. and Dickson, N. and Harris, R. and Berkley, A. J. and Johansson, J. and others},
  title   = {Quantum annealing with manufactured spins},
  journal = {Nature},
  volume  = {473},
  pages   = {194--198},
  year    = {2011},
  doi     = {10.1038/nature10012}
}

@article{Boixo2014,
  author  = {Boixo, Sergio and R{\o}nnow, Troels F. and Isakov, Sergei V. and Wang, Zhihui and Wecker, David and Lidar, Daniel A. and Martinis, John M. and Troyer, Matthias},
  title   = {Evidence for quantum annealing with more than one hundred qubits},
  journal = {Nat. Phys.},
  volume  = {10},
  pages   = {218--224},
  year    = {2014},
  doi     = {10.1038/nphys2900}
}

@article{Denchev2016,
  author  = {Denchev, Vasil S. and Boixo, Sergio and Isakov, Sergei V. and Ding, Nan and Babbush, Ryan and Smelyanskiy, Vadim and Martinis, John and Neven, Hartmut},
  title   = {What Is the Computational Value of Finite-Range Tunneling?},
  journal = {Phys. Rev. X},
  volume  = {6},
  pages   = {031015},
  year    = {2016},
  doi     = {10.1103/PhysRevX.6.031015}
}

@article{Ronnow2014,
  author  = {R{\o}nnow, Troels F. and Wang, Zhihui and Job, Joshua and Boixo, Sergio and Isakov, Sergei V. and Wecker, David and Martinis, John M. and Lidar, Daniel A. and Troyer, Matthias},
  title   = {Defining and detecting quantum speedup},
  journal = {Science},
  volume  = {345},
  pages   = {420--424},
  year    = {2014},
  doi     = {10.1126/science.1252319}
}

@article{Abbas2024,
  author = {Abbas, Amira and Ambainis, Andris and Augustino, Brandon and others},
  title = {Challenges and opportunities in quantum optimization},
  journal = {Nat. Rev. Phys.}, volume = {6}, pages = {718--735}, year = {2024},
  doi = {10.1038/s42254-024-00770-9}
}

@article{Muthukrishnan2016,
  author = {Muthukrishnan, Siddharth and Albash, Tameem and Lidar, Daniel A.},
  title = {Tunneling and Speedup in Quantum Optimization for Permutation-Symmetric Problems},
  journal = {Phys. Rev. X}, volume = {6}, pages = {031010}, year = {2016}, doi = {10.1103/PhysRevX.6.031010}
}

@book{Sachdev2011,
  author    = {Sachdev, Subir},
  title     = {Quantum Phase Transitions},
  edition   = {2},
  publisher = {Cambridge University Press},
  address   = {Cambridge},
  year      = {2011},
  doi       = {10.1017/CBO9780511973765}
}

@article{Jorg2008,
  author  = {J{\"o}rg, Thomas and Krzakala, Florent and Kurchan, Jorge and Maggs, A. C.},
  title   = {Simple Glass Models and Their Quantum Annealing},
  journal = {Phys. Rev. Lett.},
  volume  = {101},
  pages   = {147204},
  year    = {2008},
  doi     = {10.1103/PhysRevLett.101.147204}
}

@article{YoungKnysh2010,
  author  = {Young, A. P. and Knysh, S. and Smelyanskiy, V. N.},
  title   = {First-Order Phase Transition in the Quantum Adiabatic Algorithm},
  journal = {Phys. Rev. Lett.},
  volume  = {104},
  pages   = {020502},
  year    = {2010},
  doi     = {10.1103/PhysRevLett.104.020502}
}

@article{Laumann2012,
  author = {Laumann, C. R. and Moessner, R. and Scardicchio, A. and Sondhi, S. L.},
  title = {Quantum Adiabatic Algorithm and Scaling of Gaps at First-Order Quantum Phase Transitions},
  journal = {Phys. Rev. Lett.}, volume = {109}, pages = {030502}, year = {2012},
  doi = {10.1103/PhysRevLett.109.030502}
}

@article{Amin2008,
  author = {Amin, M. H. S.},
  title = {Effect of Local Minima on Adiabatic Quantum Optimization},
  journal = {Phys. Rev. Lett.}, volume = {100}, pages = {130503}, year = {2008},
  doi = {10.1103/PhysRevLett.100.130503}
}

@article{AminChoi2009,
  author  = {Amin, M. H. S. and Choi, Vicky},
  title   = {First-order quantum phase transition in adiabatic quantum computation},
  journal = {Phys. Rev. A},
  volume  = {80},
  pages   = {062326},
  year    = {2009},
  doi     = {10.1103/PhysRevA.80.062326}
}

@article{Altshuler2010,
  author  = {Altshuler, Boris and Krovi, Hari and Roland, J{\'e}r{\'e}mie},
  title   = {Anderson localization makes adiabatic quantum optimization fail},
  journal = {Proc. Natl. Acad. Sci. U.S.A.},
  volume  = {107},
  pages   = {12446--12450},
  year    = {2010},
  doi     = {10.1073/pnas.1002116107}
}

@article{Knysh2016,
  author  = {Knysh, Sergey},
  title   = {Zero-temperature quantum annealing bottlenecks in the spin-glass phase},
  journal = {Nat. Commun.},
  volume  = {7},
  pages   = {12370},
  year    = {2016},
  doi     = {10.1038/ncomms12370}
}

@article{FarhiPaths2011,
  author = {Farhi, Edward and Goldstone, Jeffrey and Gosset, David and Gutmann, Sam and Meyer, Harvey B. and Shor, Peter},
  title = {Quantum adiabatic algorithms, small gaps, and different paths},
  journal = {Quantum Inf. Comput.}, volume = {11}, pages = {181--214}, year = {2011}, eprint = {0909.4766}, archivePrefix = {arXiv}
}

@article{Choi2011,
  author = {Choi, Vicky},
  title = {Different adiabatic quantum optimization algorithms for the {NP}-complete exact cover problem},
  journal = {Proc. Natl. Acad. Sci. U.S.A.}, volume = {108}, pages = {E19--E20}, year = {2011}, doi = {10.1073/pnas.1018310108}
}

@article{DicksonAmin2011,
  author = {Dickson, Neil G. and Amin, M. H. S.},
  title = {Does Adiabatic Quantum Optimization Fail for {NP}-Complete Problems?},
  journal = {Phys. Rev. Lett.}, volume = {106}, pages = {050502}, year = {2011},
  doi = {10.1103/PhysRevLett.106.050502}
}

@article{DicksonAmin2012,
  author = {Dickson, Neil G. and Amin, Mohammad H.},
  title = {Algorithmic approach to adiabatic quantum optimization},
  journal = {Phys. Rev. A}, volume = {85}, pages = {032303}, year = {2012},
  doi = {10.1103/PhysRevA.85.032303}
}

@article{Zhou2020,
  author  = {Zhou, Leo and Wang, Sheng-Tao and Choi, Soonwon and Pichler, Hannes and Lukin, Mikhail D.},
  title   = {Quantum Approximate Optimization Algorithm: Performance, Mechanism, and Implementation on Near-Term Devices},
  journal = {Phys. Rev. X},
  volume  = {10},
  pages   = {021067},
  year    = {2020},
  doi     = {10.1103/PhysRevX.10.021067}
}

@article{Schiffer2024,
  author  = {Schiffer, Benjamin F. and Wild, Dominik S. and Maskara, Nishad and Cain, Madelyn and Lukin, Mikhail D. and Samajdar, Rhine},
  title   = {Circumventing superexponential runtimes for hard instances of quantum adiabatic optimization},
  journal = {Phys. Rev. Research},
  volume  = {6},
  pages   = {013271},
  year    = {2024},
  doi     = {10.1103/PhysRevResearch.6.013271}
}

@incollection{Karp1972,
  author = {Karp, Richard M.},
  title = {Reducibility Among Combinatorial Problems},
  booktitle = {Complexity of Computer Computations},
  editor = {Miller, Raymond E. and Thatcher, James W.},
  publisher = {Plenum Press},
  address = {New York},
  pages = {85--103},
  year = {1972}
}

@article{Lukin2001,
  author  = {Lukin, M. D. and Fleischhauer, M. and Cote, R. and Duan, L. M. and Jaksch, D. and Cirac, J. I. and Zoller, P.},
  title   = {Dipole Blockade and Quantum Information Processing in Mesoscopic Atomic Ensembles},
  journal = {Phys. Rev. Lett.},
  volume  = {87},
  pages   = {037901},
  year    = {2001},
  doi     = {10.1103/PhysRevLett.87.037901}
}

@article{Urban2009,
  author  = {Urban, E. and Johnson, T. A. and Henage, T. and Isenhower, L. and Yavuz, D. D. and Walker, T. G. and Saffman, M.},
  title   = {Observation of Rydberg blockade between two atoms},
  journal = {Nat. Phys.},
  volume  = {5},
  pages   = {110--114},
  year    = {2009},
  doi     = {10.1038/nphys1178}
}

@article{Gaetan2009,
  author  = {Ga{"e}tan, Alpha and Miroshnychenko, Yevhen and Wilk, Tatjana and Chotia, Amodsen and Viteau, Matthieu and Comparat, Daniel and Pillet, Pierre and Browaeys, Antoine and Grangier, Philippe},
  title   = {Observation of collective excitation of two individual atoms in the Rydberg blockade regime},
  journal = {Nat. Phys.},
  volume  = {5},
  pages   = {115--118},
  year    = {2009},
  doi     = {10.1038/nphys1183}
}

@article{Saffman2010,
  author  = {Saffman, M. and Walker, T. G. and M{\o}lmer, K.},
  title   = {Quantum information with Rydberg atoms},
  journal = {Rev. Mod. Phys.},
  volume  = {82},
  pages   = {2313--2363},
  year    = {2010},
  doi     = {10.1103/RevModPhys.82.2313}
}

@article{Labuhn2016,
  author  = {Labuhn, Henning and Barredo, Daniel and Ravets, Sylvain and de L{\'e}s{\'e}leuc, Sylvain and Macr{\`i}, Tommaso and Lahaye, Thierry and Browaeys, Antoine},
  title   = {Tunable two-dimensional arrays of single Rydberg atoms for realizing quantum {I}sing models},
  journal = {Nature},
  volume  = {534},
  pages   = {667--670},
  year    = {2016},
  doi     = {10.1038/nature18274}
}

@article{Endres2016,
  author  = {Endres, Manuel and Bernien, Hannes and Keesling, Alexander and Levine, Harry and Anschuetz, Eric R. and Krajenbrink, Alexandre and Senko, Crystal and Vuleti{\'c}, Vladan and Greiner, Markus and Lukin, Mikhail D.},
  title   = {Atom-by-atom assembly of defect-free one-dimensional cold atom arrays},
  journal = {Science},
  volume  = {354},
  pages   = {1024--1027},
  year    = {2016},
  doi     = {10.1126/science.aah3752}
}

@article{Bernien2017,
  author  = {Bernien, Hannes and Schwartz, Sylvain and Keesling, Alexander and Levine, Harry and Omran, Ahmed and Pichler, Hannes and Choi, Soonwon and Zibrov, Alexander S. and Endres, Manuel and Greiner, Markus and Vuleti{\'c}, Vladan and Lukin, Mikhail D.},
  title   = {Probing many-body dynamics on a 51-atom quantum simulator},
  journal = {Nature},
  volume  = {551},
  pages   = {579--584},
  year    = {2017},
  doi     = {10.1038/nature24622}
}

@article{BrowaeysLahaye2020,
  author  = {Browaeys, Antoine and Lahaye, Thierry},
  title   = {Many-body physics with individually controlled Rydberg atoms},
  journal = {Nat. Phys.},
  volume  = {16},
  pages   = {132--142},
  year    = {2020},
  doi     = {10.1038/s41567-019-0733-z}
}

@article{Ebadi2021,
  author  = {Ebadi, Sepehr and Wang, Tout T. and Levine, Harry and Keesling, Alexander and Semeghini, Giulia and Omran, Ahmed and Bluvstein, Dolev and Samajdar, Rhine and Pichler, Hannes and Ho, Wen Wei and others},
  title   = {Quantum phases of matter on a 256-atom programmable quantum simulator},
  journal = {Nature},
  volume  = {595},
  pages   = {227--232},
  year    = {2021},
  doi     = {10.1038/s41586-021-03582-4}
}

@article{Scholl2021,
  author  = {Scholl, Pascal and Schuler, Michael and Williams, Hannah J. and Eberharter, Alexander A. and Barredo, Daniel and Schymik, Kai-Niklas and Lienhard, Vincent and Henry, Louis-Paul and Lang, Thomas C. and Lahaye, Thierry and L{\"a}uchli, Andreas M. and Browaeys, Antoine},
  title   = {Quantum simulation of 2D antiferromagnets with hundreds of Rydberg atoms},
  journal = {Nature},
  volume  = {595},
  pages   = {233--238},
  year    = {2021},
  doi     = {10.1038/s41586-021-03585-1}
}

@article{Pichler2018,
  author        = {Pichler, Hannes and Wang, Sheng-Tao and Zhou, Leo and Choi, Soonwon and Lukin, Mikhail D.},
  title         = {Quantum Optimization for Maximum Independent Set Using Rydberg Atom Arrays},
  journal       = {arXiv e-prints},
  pages         = {arXiv:1808.10816},
  year          = {2018},
  eprint        = {1808.10816},
  archivePrefix = {arXiv},
  primaryClass  = {quant-ph}
}

@article{Clark1990,
  author  = {Clark, Brent N. and Colbourn, Charles J. and Johnson, David S.},
  title   = {Unit disk graphs},
  journal = {Discrete Math.},
  volume  = {86},
  pages   = {165--177},
  year    = {1990},
  doi     = {10.1016/0012-365X(90)90358-O}
}

@article{Byun2022,
  author  = {Byun, Andrew and Kim, Minhyuk and Ahn, Jaewook},
  title   = {Finding the Maximum Independent Sets of Platonic Graphs Using Rydberg Atoms},
  journal = {PRX Quantum},
  volume  = {3},
  pages   = {030305},
  year    = {2022},
  doi     = {10.1103/PRXQuantum.3.030305}
}

@article{Kim2022,
  author  = {Kim, Minhyuk and Kim, Kangheun and Hwang, Jaeyong and Moon, Eun-Gook and Ahn, Jaewook},
  title   = {Rydberg quantum wires for maximum independent set problems},
  journal = {Nat. Phys.},
  volume  = {18},
  pages   = {755--759},
  year    = {2022},
  doi     = {10.1038/s41567-022-01629-5}
}

@article{Nguyen2023,
  author  = {Nguyen, Minh-Thi and Liu, Jin-Guo and Wurtz, Jonathan and Lukin, Mikhail D. and Wang, Sheng-Tao and Pichler, Hannes},
  title   = {Quantum Optimization with Arbitrary Connectivity Using Rydberg Atom Arrays},
  journal = {PRX Quantum},
  volume  = {4},
  pages   = {010316},
  year    = {2023},
  doi     = {10.1103/PRXQuantum.4.010316}
}

@article{Lanthaler2023,
  author  = {Lanthaler, Martin and Dlaska, Clemens and Ender, Kilian and Lechner, Wolfgang},
  title   = {Rydberg-Blockade-Based Parity Quantum Optimization},
  journal = {Phys. Rev. Lett.},
  volume  = {130},
  pages   = {220601},
  year    = {2023},
  doi     = {10.1103/PhysRevLett.130.220601}
}

@article{Ebadi2022,
  author  = {Ebadi, Sepehr and Keesling, Alexander and Cain, Madelyn and Wang, Tout T. and Levine, Harry and Bluvstein, Dolev and Semeghini, Giulia and Omran, Ahmed and Liu, Jinguo and Samajdar, Rhine and Luo, Xiu-Zhe and Nash, Beatrice and Gao, Xun and Barak, Boaz and Farhi, Edward and Sachdev, Subir and Gemelke, Nathan and Zhou, Leo and Choi, Soonwon and Pichler, Hannes and Wang, Sheng-Tao and Greiner, Markus and Vuleti{\'c}, Vladan and Lukin, Mikhail D.},
  title   = {Quantum optimization of maximum independent set using Rydberg atom arrays},
  journal = {Science},
  volume  = {376},
  pages   = {1209--1215},
  year    = {2022},
  doi     = {10.1126/science.abo6587}
}

@article{Zhao2025,
  author = {Zhao, Xianjue and Ge, Peiyun and Yu, Hongye and You, Li and Wilczek, Frank and Wu, Biao},
  title = {Quantum Hamiltonian algorithms for maximum independent sets},
  journal = {Natl. Sci. Rev.}, volume = {12}, pages = {nwaf304}, year = {2025}, doi = {10.1093/nsr/nwaf304}
}

@article{Andrist2023,
  author = {Andrist, Ruben S. and Schuetz, Martin J. A. and Minssen, Pierre and Yalovetzky, Romina and Chakrabarti, Shouvanik and Herman, Dylan and Kumar, Niraj and Salton, Grant and Shaydulin, Ruslan and Sun, Yue and Pistoia, Marco and Katzgraber, Helmut G.},
  title = {Hardness of the maximum-independent-set problem on unit-disk graphs and prospects for quantum speedups},
  journal = {Phys. Rev. Research}, volume = {5}, pages = {043277}, year = {2023}, doi = {10.1103/PhysRevResearch.5.043277}
}

@article{ValiantVazirani1986,
  author = {Valiant, L. G. and Vazirani, V. V.},
  title = {{NP} is as easy as detecting unique solutions},
  journal = {Theoretical Computer Science},
  volume = {47},
  pages = {85--93},
  year = {1986}
}

@article{Jansen2007,
 author={Jansen, Sabine and Ruskai, Mary-Beth and Seiler, Ruedi},
 title={Bounds for the adiabatic approximation with applications to quantum computation},
 journal={J. Math. Phys.}, volume={48}, pages={102111}, year={2007}, doi={10.1063/1.2798382}
}

@article{Bombieri2025,
 author={Bombieri, Lisa and Zeng, Zhongda and Tricarico, Roberto and Lin, Rui and Notarnicola, Simone and Cain, Madelyn and Lukin, Mikhail D. and Pichler, Hannes},
 title={Quantum Adiabatic Optimization with Rydberg Arrays: Localization Phenomena and Encoding Strategies},
 journal={PRX Quantum}, volume={6}, pages={020306}, year={2025}, doi={10.1103/PRXQuantum.6.020306}
}

@article{Serret2020,
 author={Serret, Michel Fabrice and Marchand, Bertrand and Ayral, Thomas},
 title={Solving optimization problems with Rydberg analog quantum computers: Realistic requirements for quantum advantage using noisy simulation and classical benchmarks},
 journal={Phys. Rev. A}, volume={102}, pages={052617}, year={2020}, doi={10.1103/PhysRevA.102.052617}
}

@article{Cazals2026,
 author={Cazals, Pierre and Fran{\c c}ois, Aymeric and Henriet, Lo{\"i}c and Leclerc, Lucas and Marin, Malory and Naghmouchi, Yassine and da Silva Coelho, Wesley and Sikora, Florian and Vitale, Vittorio and Watrigant, R{\'e}mi and Witt Garzillo, Monique and Dalyac, Constantin},
 title={Identifying hard native instances for the maximum-independent-set problem on neutral-atom quantum processors},
 journal={Phys. Rev. Applied}, volume={25}, pages={034085}, year={2026}, doi={10.1103/8gjv-ll1f}
}

@article{Schuetz2025,
 author={Schuetz, Martin J. A. and Andrist, Ruben S. and Salton, Grant and Yalovetzky, Romina and Raymond, Rudy and Sun, Yue and Acharya, Atithi and Chakrabarti, Shouvanik and Pistoia, Marco and Katzgraber, Helmut G.},
 title={Quantum compilation toolkit for Rydberg atom arrays with implications for problem hardness and quantum speedups},
 journal={Phys. Rev. Research}, volume={7}, pages={033107}, year={2025}, doi={10.1103/7dkh-crjj}
}

@article{Schuetz2026,
 author={Schuetz, Martin J. A. and Yalovetzky, Romina and Andrist, Ruben S. and Salton, Grant and Sun, Yue and Raymond, Rudy and Chakrabarti, Shouvanik and Acharya, Atithi and Shaydulin, Ruslan and Pistoia, Marco and Katzgraber, Helmut G.},
 title={Quantum-informed reduction algorithm for the maximum independent set problem},
 journal={Phys. Rev. Research}, volume={8}, pages={033296}, year={2026}, doi={10.1103/nh3b-1wv5}
}

@article{Jeong2025,
 author={Jeong, Seokho and Park, Juyoung and Ahn, Jaewook},
 title={Quantum-Enhanced Simulated Annealing Using Rydberg Atoms},
 journal={Adv. Quantum Technol.}, volume={8}, pages={e2500070}, year={2025}, doi={10.1002/qute.202500070}
}

@book{AroraBarak2009,
 author={Arora, Sanjeev and Barak, Boaz},
 title={Computational Complexity: A Modern Approach},
 publisher={Cambridge University Press}, year={2009}
}

@inproceedings{Schaefer1978,
 author={Schaefer, Thomas J.},
 title={The complexity of satisfiability problems},
 booktitle={Proceedings of the Tenth Annual ACM Symposium on Theory of Computing},
 pages={216--226}, publisher={ACM}, year={1978}, doi={10.1145/800133.804350}
}

@article{CrossonBowen2017,
 author={Crosson, Elizabeth and Bowen, John},
 title={Quantum ground state isoperimetric inequalities for the energy spectrum of local Hamiltonians},
 journal={arXiv e-prints}, year={2017}, eprint={1703.10133}, archivePrefix={arXiv}, primaryClass={quant-ph}
}

@article{Mertzios2023,
 author={Mertzios, George B. and Molter, Hendrik and Niedermeier, Rolf and Zamaraev, Viktor and Zschoche, Philipp},
 title={Computing maximum matchings in temporal graphs},
 journal={J. Comput. Syst. Sci.}, volume={137}, pages={1--19}, year={2023}, doi={10.1016/j.jcss.2023.04.005}
}

@article{Mandra2018,
  author  = {Mandr{\`a}, Salvatore and
             Katzgraber, Helmut G.},
  title   = {A deceptive step towards quantum
             speedup detection},
  journal = {Quantum Sci. Technol.},
  volume  = {3},
  pages   = {04LT01},
  year    = {2018},
  doi     = {10.1088/2058-9565/aac8b2}
}
\clearpage
\begingroup
\appendix
\section*{End Matter}
\refstepcounter{section}\label{app:reduction}
\prlhead{Appendix: Proofs of the graph-construction lemmas}
We give the details of the deterministic reduction used in Theorem~\ref{thm:hard}.

\begin{proof}[Proof of Lemma~\ref{lem:constraints}]
Write $F$ as a sequence of \textsc{nand} gates. Introduce a variable $c_0$ and impose $R(c_0,c_0,\neg c_0)$ to enforce $c_0=0$. For each gate $y=N(u,v)$, introduce four fresh auxiliary bits $a,b,c,d$ and impose
\begin{equation}
\begin{split}
 R(a,b,u),\quad R(c,d,\neg u),\\
 R(b,d,\neg v),\quad R(y,d,c_0).
\end{split}
\end{equation}
With $c_0=0$, the corresponding equations are
\begin{equation}
\begin{aligned}
 a+b&=1-u,\qquad c+d=u,\\
 b+d&=v,\qquad y+d=1.
\end{aligned}
\end{equation}
Adding the first two gives $a+b+c+d=1$. Exactly one of these four bits is one; $c+d=u$ and $b+d=v$ determine which. The unique solution is
\begin{equation}
\begin{aligned}
 a&=(1-u)(1-v),& b&=(1-u)v,\\
 c&=u(1-v),& d&=uv,\quad y=1-uv.
\end{aligned}
\end{equation}
It satisfies all four equations and gives the correct \textsc{nand} output, also when $u=v$.

Use distinct auxiliary bits for different gates and reuse each output as the appropriate input to later gates. Add $R(o,c_0,c_0)$ to fix the final output $o=1$, and $R(x_i,\neg x_i,c_0)$ for each free input not yet occurring. The latter is satisfied for either value of $x_i$. Evaluating the gates in order shows that every satisfying input has exactly one extension to the constraints; conversely, any satisfying assignment gives the correct output at each gate and thus a satisfying input of $F$. Four constraints per gate, at most one per free input, and the two constraints fixing $c_0,o$ suffice, so the construction is polynomial-time.
\end{proof}

\begin{proof}[Proof of Lemma~\ref{lem:logic}]
Number the $3t$ literal positions consecutively. At each position $i$, add adjacent vertices $v_i^0,v_i^1$ representing the two values of its variable. For a variable occurring at positions $i_1,\ldots,i_d$ in increasing order, add the edges
\begin{equation}
 v_{i_j}^0 v_{i_{j+1}}^1,\qquad v_{i_j}^1 v_{i_{j+1}}^0,
 \quad j=1,\ldots,d-1.
 \label{eq:wire}
\end{equation}
For a positive literal write $\tau_i=v_i^1,f_i=v_i^0$, and for a negative literal write $\tau_i=v_i^0,f_i=v_i^1$. Add a vertex $e_i$ at each position. In each constraint join the three $\tau_i$ into a triangle and the three $e_i$ into another triangle; add each edge $e_i f_i$. This gives nine vertices per constraint [Fig.~\ref{fig:local}(a)].

An independent set selects at most one value vertex per position and one $e_i$ per constraint, so $\alpha(\Gamma)\le4t$. Equality requires one value vertex at every position and one $e_i$ per constraint. Equation~\eqref{eq:wire} then enforces consistent variable values. The $\tau_i$ triangle allows at most one true literal, and selecting $e_i$ requires the corresponding literal to be true. Thus each constraint has exactly one true literal. Conversely, a satisfying assignment selects all corresponding value vertices and the $e_i$ at each unique true literal. These vertices are independent, including across constraints because the consistency edges join opposite values. The assignment is recovered from the value vertices and uniquely determines the entire set.

Each value vertex has at most three consistency neighbors (one at its own position and one at each adjacent occurrence). Each $\tau_i$ has two further neighbors, each $f_i$ one, and each $e_i$ has degree three. The maximum degree is at most five; the construction uses $O(t)$ vertices and edges.
\end{proof}

\begin{proof}[Proof of Lemma~\ref{lem:bounded}]
Complete each $f_i$ in $\Gamma$ to a triangle with new vertices $p_i,q_i$. Add independent vertices $Z=\{Z_1,\ldots,Z_{2t}\}$. For $j=1,\ldots,t$, join $Z_{2j-1},Z_{2j}$ to the six $p_i,q_i$ of constraint $j$. For $j=1,\ldots,t-1$, add a disjoint $K_2$ and join both its vertices to $Z_{2j},Z_{2j+1}$ [Fig.~\ref{fig:local}(b)].

The vertices outside $Z$ are partitioned into $5t$ triangles and $t-1$ edges, bounding their independent-set contribution by $6t-1$. Suppose $s<2t$ vertices of $Z$ are selected. Of the $2t-1$ consecutive pairs, at most $2t-s-1$ have neither endpoint selected. At least $s$ pairs therefore have a selected endpoint. Each such odd pair excludes the six corresponding $p_i,q_i$, lowering the contribution of that constraint from at most five to at most four by Lemma~\ref{lem:logic}. Each such even pair excludes its added $K_2$. The total size is at most $(6t-1)-s+s=6t-1$.

Selecting all of $Z$ excludes every added vertex outside $Z$ and leaves exactly $\Gamma$. For satisfiable constraints, $\alpha(\Gamma)=4t$, so $\alpha(G)=6t$, and every MIS is $A=Z\cup J$ for an MIS $J$ of $\Gamma$. Lemma~\ref{lem:logic} gives the required bijection.

Deleting $A$ removes every consistency edge, every $e_i f_i$ edge, and every edge incident to $Z$. In each constraint the $\tau_i$ and $e_i$ triangles each leave a $K_2$; the three completed $f_i$ triangles leave two $K_2$'s and one $K_3$. Together with the $t-1$ added edges this gives
\begin{equation}
 G[V\setminus A]=(5t-1)K_2\sqcup tK_3,\qquad |A|-r=1.
 \label{eq:boundedcounts}
\end{equation}
A unique satisfying assignment thus implies $G\in\cG_{\rm Exp}(3,1)$.

Each $Z_j$ has at most eight neighbors (six from an odd pair and two from an even pair). The degree of any vertex of $\Gamma$ increases by at most two, and every other added vertex has degree at most four. The maximum degree is at most eight. There are $9t+6t+2t+2(t-1)=19t-2$ vertices and $O(t)$ edges.
\end{proof}

\endgroup

\clearpage
\onecolumngrid
\setcounter{page}{1}
\gdef\thepage{S\arabic{page}}
\pagestyle{plain}
\begingroup

\begingroup
\setcounter{section}{0}
\setcounter{equation}{0}
\setcounter{secnumdepth}{2}
\makeatletter
\@removefromreset{equation}{section}
\@removefromreset{equation}{subsection}
\def\p@subsection{}
\makeatother
\renewcommand{\thesection}{S\arabic{section}}
\renewcommand{\thesubsection}{\thesection.\arabic{subsection}}
\renewcommand{\theHsection}{SM.\arabic{section}}
\renewcommand{\theHsubsection}{\theHsection.\arabic{subsection}}
\renewcommand{\theHequation}{SM.\arabic{equation}}
\renewcommand{\theequation}{S\arabic{equation}}
\theoremstyle{prlrunin}
\newtheorem{smdefinition}{Definition}
\newtheorem{smlemma}{Lemma}
\newtheorem{smtheorem}{Theorem}
\newtheorem{smcorollary}{Corollary}
\renewcommand{\thesmdefinition}{S\arabic{smdefinition}}
\renewcommand{\thesmlemma}{S\arabic{smlemma}}
\renewcommand{\thesmtheorem}{S\arabic{smtheorem}}
\renewcommand{\thesmcorollary}{S\arabic{smcorollary}}
\begin{center}
{\Large\bfseries Supplemental Material}\par\medskip
{\large When Exponentially Small Quantum-Annealing Gaps Meet Classical Hardness}
\end{center}

\setcounter{tocdepth}{2}

\setcounter{tocdepth}{2}

\makeatletter
\let\SMoriginaladdcontentsline\addcontentsline
\renewcommand{\addcontentsline}[3]{%
  \def\SMfile{#1}%
  \def\SMtoc{toc}%
  \ifx\SMfile\SMtoc
    \SMoriginaladdcontentsline{smtoc}{#2}{#3}%
  \else
    \SMoriginaladdcontentsline{#1}{#2}{#3}%
  \fi
}

\begin{center}
  \large\bfseries Contents
\end{center}

\begingroup

\newcommand{\SMtocline}[4]{%
  \par\begingroup
  \leftskip=#1\relax
  \parindent=0pt
  \parfillskip=0pt
  \hangindent=#2\relax
  \hangafter=1
  \def\numberline##1{\makebox[#2][l]{##1.}}%
  \noindent #3\unskip\nobreak\hspace{0.3em}%
\cleaders\hbox{\normalfont.\kern0.15em}\hfill
\nobreak\hspace{0.3em}%
\hbox{#4}\par
  \endgroup
}

\renewcommand{\l@section}[2]{%
  \SMtocline{0pt}{2em}{#1}{#2}%
}
\renewcommand{\l@subsection}[2]{%
  \SMtocline{2em}{3em}{#1}{#2}%
}

\@starttoc{smtoc}

\endgroup
\makeatother

\section{Proof strategy and basic notations}\label{sec:smroadmap}

The two spectral results are based on the same physical mechanism. Recall that $A$ is the unique MIS, with $M$ vertices, and that $B=V\setminus A$ consists of $r$ disjoint cliques. At zero transverse field, with all edge interactions larger than the positive detuning, the configuration occupying all of $A$ is the ground state. Let $I_B$ be any independent set obtained by occupying one vertex in every clique of $B$ and none in $A$. Writing $E_{\rm cl}$ for the classical energy in units of the positive detuning, we have
\begin{equation}
 E_{\rm cl}(A)=-M,\qquad E_{\rm cl}(I_B)=-r,\qquad
 E_{\rm cl}(I_B)-E_{\rm cl}(A)=M-r\le k_0,
\end{equation}
Here $k_0$ is fixed independently of the graph size, and there are at least $2^r$ choices of $I_B$. As we show below, at weak transverse field the energy lowering within the subspace supported on $B$ is larger than that within the subspace supported on $A$: an excitation in a clique can be removed and reinserted at several different vertices. This produces competition between the two families at weak driving. Comparing these two energies alone, however, cannot establish a small gap, because other configurations may also contribute to low-energy eigenstates.

\emph{(1) Energy crossing.} Count the occupied vertices in $B$. The count is zero in $A$ and $r$ in $I_B$. Choose a threshold between zero and $r$, and temporarily set to zero the spin-flip matrix elements that connect configurations on opposite sides of the threshold. This gives two separate Hamiltonians. We prove that their ground energies cross as the field varies.

\emph{(2) Energy barrier.} A single spin flip changes the count by at most one. Near the threshold, we prove that every state restricted to those intermediate configurations has an energy above the crossing energy. Using the eigenvalue equation, we bound how much probability can reach the threshold from the low-energy states on either side.

\emph{(3) Gap bound.} Restore the matrix elements removed in step (1). Their effect on the two lowest energies is exponentially small, because the relevant states have exponentially little probability on the configurations connected by these matrix elements. This proves an exponentially small gap of the original Hamiltonian, without assuming that it has an exact level crossing.

For the super-exponential subclass, the large set $Z\subseteq A$ in Definition~\ref{def:super} has identical neighbors. We count occupied vertices in $Z$ instead. Partially emptying $Z$ loses many excitations without allowing occupation of its common neighbors at ideal blockade. The resulting stronger energy barrier gives the super-exponential bound.

The energy estimates are developed in Sec.~\ref{sec:smenergy}, and the general gap argument in Sec.~\ref{sec:strip}. Sections~\ref{sec:smexp} and~\ref{sec:smsuper} apply them to the two graph classes. The classical complexity proofs are independent of the spectral analysis and appear in Secs.~\ref{sec:smhard} and~\ref{sec:easyproofs}.

\prlhead{Graph notation}
Let $G=(V,E)$ have $n=|V|$ vertices. In the spectral analysis, $G\in\cG_{\rm Exp}(b,k_0)$, $A$ is its unique MIS, $M=|A|$, and $B=V\setminus A$. The induced subgraph $G[B]$ consists of $r$ disjoint complete graphs $K_{m_i}$, with $2\le m_i\le b$. Define $k=M-r$ and $\chi=b+1$. Then
\begin{equation}
 1\le k\le k_0,\qquad
 n=M+\sum_{i=1}^{r}m_i,\qquad
 3M-2k_0\le n\le\chi M.
\end{equation}
For fixed $b,k_0$, both $M$ and $r$ are proportional to $n$ at large $n$. We use $f=O(g)$ for an upper bound by a constant times $g$, $f=\Omega(g)$ for a positive constant lower bound of this form, and $f=\Theta(g)$ when both hold. The asymptotic variable is $M$ (equivalently $n$), unless stated otherwise. The graph admits a proper coloring with $\chi$ colors: give every vertex of $A$ the same color and use at most $b$ other colors to color the vertices within each clique of $B$ differently. A proper coloring means that adjacent vertices have different colors. We will use the fact that vertices of a single color form an independent set. All constants in the spectral proof may depend on $b,k_0$, but not on $M$ or the edges between $A$ and $B$.

For a vertex set $S$, write $N(S)$ for the vertices adjacent to at least one vertex in $S$, and $N_A(S)=N(S)\cap A$. The independence number $\alpha(G)$ is the size of a maximum independent set of $G$. For an independent set $S\subseteq B$, the largest independent set whose intersection with $B$ is exactly $S$ is $S\cup(A\setminus N_A(S))$. Its size is $M+|S|-|N_A(S)|$. If $S\ne\varnothing$, uniqueness of the MIS requires this size to be strictly smaller than $M$. Hence
\begin{equation}
 |N_A(S)|\ge |S|+1\quad(S\ne\varnothing),\qquad
 |N_A(\{u\})|\ge2\quad(u\in B).
 \label{eq:smhall}
\end{equation}
This is the condition in Eq.~\eqref{eq:hall} of the main text.

\prlhead{Basis states and Hamiltonian}
We use the occupation-number basis $|n_1,\ldots,n_n\rangle$, where $n_i=0,1$ are the eigenvalues of the occupation operators. Equivalently, let $C=\{i:n_i=1\}$ and denote the basis state by $|C\rangle$. A configuration is simply this subset of occupied vertices. In particular, $|C|$ is the number of excitations. We use $I$ in place of $C$ when the occupied vertices form an independent set.

In Eq.~\eqref{eq:HU} of the main text, the dimensionless transverse field is $\eps=\Omega/(2\delta)$ and $U_{ij}=V_{ij}/\delta$ is the dimensionless interaction on edge $\{i,j\}$. Write $U=\min_{\{i,j\}\in E}U_{ij}$; the subscript $U$ on $H_U$ denotes the finite-interaction Hamiltonian with all the original $U_{ij}$, not an assumption of equal interactions. Define $e(C)=|E(G[C])|$, the number of graph edges with both endpoints occupied. Write $C\triangle C'$ for the symmetric difference, i.e., vertices in exactly one of the two sets. The diagonal energy and the single-spin-flip matrix elements are
\begin{equation}
 \begin{split}
 E_{\rm cl}(C)&=\langle C|H_U|C\rangle=-|C|+\sum_{\{i,j\}\in E(G[C])}U_{ij}\ge -|C|+Ue(C),\\
 \langle C'|H_U|C\rangle&=-\eps\quad\text{if }|C\triangle C'|=1.
 \end{split}
\end{equation}
All other off-diagonal matrix elements vanish. We refer to the off-diagonal spin-flip term as hopping between basis states; it does not mean physical motion of atoms.

At ideal blockade only independent sets are retained (equivalently, the Hilbert space excludes simultaneous occupation of the two endpoints of any graph edge), so $e(I)=0$. We call these blockade-allowed configurations (or simply allowed configurations), and all other configurations blockade-violating (or violating). The ideal-blockade Hamiltonian $H_\infty$ has diagonal entries $-|I|$ and off-diagonal entries $-\eps$ for allowed single-spin flips. This definition is equivalent to projecting the finite Hamiltonian onto the independent-set subspace.

For either Hamiltonian, write $E_0$ and $E_1$ for its lowest and second-lowest eigenvalues (counting multiplicity); the gap is $\Delta(\eps)=E_1-E_0$. We write $E_0(H)$ for the lowest eigenvalue of any specified Hamiltonian $H$. When needed, the subscript $U$ or $\infty$ distinguishes the two Hamiltonians. We write $\Delta_{\min}=\min_{\eps\ge0}\Delta(\eps)$.

\prlhead{Restricting a Hamiltonian to selected basis states}
For a collection $X$ of configurations, let $P_X=\sum_{C\in X}|C\rangle\langle C|$. The restricted Hamiltonian $H_X$ is the matrix $P_XHP_X$ acting only on the span of these basis states, not on the full Hilbert space. Thus no extra zero eigenvalues are introduced by the projection. For instance, if $X$ consists of all subsets of $A$ (and no other configurations), then $H_X$ describes $M$ independent driven spins. Write $H_{X,U}$ and $H_{X,\infty}$ for the restrictions at finite and ideal blockade, and $E_{X,U},E_{X,\infty}$ for their lowest eigenvalues. In the ideal case only the independent sets in $X$ are retained. The variational principle implies that the lowest eigenvalue of any such restriction is at least the lowest eigenvalue of the unrestricted Hamiltonian.

For a state $|\psi\rangle=\sum_C\psi_C|C\rangle$, write $|\psi_X\rangle=P_X|\psi\rangle$; this vector is not in general normalized. Its squared norm is the probability of measuring a configuration in $X$ when $\psi$ is normalized. We use $\langle x,Oy\rangle=\langle x|O|y\rangle$ for matrix elements and $\langle O\rangle=\langle\psi|O|\psi\rangle$ for expectation values, also for unnormalized vectors, and $\norm{O}$ for the operator norm, i.e., the largest singular value of $O$. For vectors, $\norm{\psi}$ denotes the Hilbert-space norm.

We use the ordinary inequality symbol also for Hermitian operators: $H\ge K$ means that $H-K$ is positive semidefinite, or equivalently,
\begin{equation}
 \langle\psi|H-K|\psi\rangle\ge0
 \quad\text{for every }|\psi\rangle.
\end{equation}
This is an operator inequality, not an entry-by-entry inequality between matrices. In particular, $H\ge a\mathbb I$ means that every eigenvalue of $H$ is at least $a$, where $\mathbb I$ is the identity operator. Scalar terms added to or subtracted from an operator are understood to multiply $\mathbb I$.

\prlhead{Field scale}
We parametrize the weak transverse field as
\begin{equation}
 \eps=\frac{c}{\sqrt M},\qquad
 c_-^2=\frac{1}{8\chi},\qquad c_+^2=2k_0,
 \qquad 0\le c\le c_+.
 \label{eq:window}
\end{equation}
The constants $c_-,c_+$ specify a field interval, not new physical control parameters. We will prove that the two restricted ground energies exchange their ordering between $c_-$ and $c_+$, so that a small gap occurs at $\eps_*=c_*/\sqrt M$ with $c_-<c_*<c_+$.

\section{Energy estimates}\label{sec:smenergy}

\subsection{Ideal blockade: counting allowed flips}
The transverse field connects an independent set to other independent sets obtained by adding or removing one occupied vertex. We first count these possible transitions, and then use the counts to bound the energy of an arbitrary superposition of independent sets. This is an exact bound, not a perturbation expansion in the transverse field.

\begin{smlemma}[Allowed additions and removals]\label{lem:smcounts}
For an independent set $I$, let $q(I)=M-|I|$ be the number of excitations missing relative to the MIS, and $j(I)=|I\cap B|$ be the number of occupied vertices in $B$. Denote the number of unoccupied vertices in $X=A,B$ that can be added while preserving independence, or the number of occupied vertices in $X$ that can be removed by $d_X^+(I)$ or $d_X^-(I)$, respectively. Then
\begin{equation}
 d_A^-=M-j-q,\qquad d_B^-=j.
\end{equation}
If $j\ge1$, then $q\ge1$ and
\begin{equation}
 d_A^+\le q-1,\qquad d_B^+\le b(q-1).
 \label{eq:degrees}
\end{equation}
For $j=0$, $d_A^+=q$ and $d_B^+\le b\max(q-1,0)$. Moreover, on any $\chi$-colorable graph $D$ with independence number $M_D$, the total number of allowed additions to an independent set $I$ is at most $\chi(M_D-|I|)$.
\end{smlemma}
\begin{proof}
The removal counts follow from $|I\cap A|=M-j-q$. If $j\ge1$, uniqueness of $A$ gives $q\ge1$. There are $j+q$ unoccupied vertices in $A$. At least $j+1$ of them are blocked by $I\cap B$, by Eq.~\eqref{eq:smhall}. Thus
\begin{equation}
 d_A^+\le (j+q)-(j+1)=q-1.
\end{equation}
Let $A\setminus I$ be the set of unoccupied vertices in $A$. A clique in $B$ is compatible with $I\cap A$ if at least one of its vertices has no occupied neighbor in $A$. If there are $s>0$ compatible cliques, choose one compatible vertex from each clique. They form an independent set $S$ with $|S|=s$ and $N_A(S)\subseteq A\setminus I$. Therefore
\begin{equation}
 s+1\le |N_A(S)|\le |A\setminus I|=j+q.
\end{equation}
Exactly $j$ cliques are already occupied and cannot receive another vertex. Each remaining compatible clique contributes at most $b$ additions, so $d_B^+\le b(s-j)\le b(q-1)$ for $j\ge1$. The same reasoning applies for $j=0,q\ge1$ if any compatible clique exists; for $q=0$, $I=A$ and there is no addition. Since $A$ is independent, $d_A^+=q$ for $j=0$.

Finally, let $d^+$ vertices be addable to $I$ in a $\chi$-colorable graph $D$. One color contains at least $d^+/\chi$ of them, all mutually nonadjacent. They can be added simultaneously, so $|I|+d^+/\chi\le M_D$. Rearranging gives the last bound.
\end{proof}

\begin{smlemma}[Quadratic-form bound at ideal blockade]\label{lem:smyoung}
Let $\hat Q=\sum_I q(I)|I\rangle\langle I|$. The parameters $t_A,t_B>0$ are auxiliary numbers used in Young's inequality $2xy\le tx^2+y^2/t$ for $t>0$; they are not times. For any wave function $\psi$ supported on a subset of allowed configurations,
\begin{equation}
\begin{split}
 \langle\psi,(H_\infty+M)\psi\rangle\ge
 \sum_I |\psi_I|^2\bigl[&q(I)-\eps^2(t_A d_A^-+t_Bd_B^-)-t_A^{-1}d_A^+-t_B^{-1}d_B^+\bigr].
\end{split}\label{eq:young}
\end{equation}
The bound holds also for any restriction to a subset of basis states or after setting any subset of the spin-flip matrix elements to zero.
\end{smlemma}
\begin{proof}
Consider a single spin flip between $I$ and $I'=I\cup\{v\}$, with $v$ belonging to $X=A$ or $B$. Its contribution to the energy is bounded by
\begin{equation}
 -2\eps\operatorname{Re}(\overline{\psi_{I'}}\psi_I)
 \ge -2\eps|\psi_{I'}||\psi_I|
 \ge -t_X\eps^2|\psi_{I'}|^2-t_X^{-1}|\psi_I|^2,
\end{equation}
where the second inequality follows by expanding
$(\sqrt{t_X}\eps|\psi_{I'}|-|\psi_I|/\sqrt{t_X})^2\ge0$.
At a given $I$, the coefficient $-t_X\eps^2$ occurs once for each allowed removal in $X$, while $-t_X^{-1}$ occurs once for each addition. Summing these contributions and adding the diagonal energy $q(I)$ yields Eq.~\eqref{eq:young}. Using full flip counts in a restricted graph can only weaken the resulting bound.
\end{proof}

\begin{smcorollary}[Coloring bound]\label{cor:smcolor}
For any graph $D$ admitting a proper coloring with at most $\chi$ colors, let $M_D=\alpha(D)$ and $N_D=|V(D)|$. Write $H_\infty(D)$ for its ideal-blockade Hamiltonian and $q_D(I)=M_D-|I|$, with $\hat Q_D=\sum_I q_D(I)|I\rangle\langle I|$. Then
\begin{align}
 E_0(H_\infty(D))&\ge -M_D-\chi M_D\eps^2\ge -M_D-\chi N_D\eps^2,\label{eq:colorenergy}\\
 H_\infty(D)+M_D&\ge \tfrac12\hat Q_D-2\chi M_D\eps^2\mathbb I,
 \label{eq:smcolorop}
\end{align}
The operator bound holds on every restriction to a subset of its occupation basis states.
\end{smcorollary}
\begin{proof}
The same spin-flip estimate applies to any graph, because its derivation used only the matrix element $-\eps$. Apply it with one positive auxiliary parameter $t_A=t_B=\lambda$ and use $d^-\le M_D$, $d^+\le\chi q_D$ from Lemma~\ref{lem:smcounts}. This gives
\begin{equation}
 H_\infty(D)+M_D\ge (1-\chi/\lambda)\hat Q_D-\lambda M_D\eps^2\mathbb I.
\end{equation}
Taking $\lambda=\chi$ yields the energy bound; taking $\lambda=2\chi$ yields Eq.~\eqref{eq:smcolorop}.
\end{proof}

\subsection{Finite blockade: a lower bound on all configurations}\label{sec:finite}
At finite blockade, occupied configurations need not be independent sets. We must control these additional states without taking $U\to\infty$.

\begin{smdefinition}[Energy penalties for arbitrary configurations]\label{def:smweight}
We extend the definition of $q$ from independent sets to all configurations:
\begin{equation}
 q(C)=M-\alpha(G[C]),\qquad W(C)=q(C)+Ue(C).
\end{equation}
The quantity $q(C)$ is the number of vertices by which the largest independent subset of $C$ falls short of the MIS. The diagonal operators corresponding to these numbers are
\begin{equation}
 \hat Q=\sum_C q(C)|C\rangle\langle C|,\qquad
 \hat N_{\rm pair}=\sum_{\{i,j\}\in E}\hat n_i\hat n_j,\qquad
 \hat W=\hat Q+U\hat N_{\rm pair}.
\end{equation}
Here $\hat n_i|C\rangle=n_i|C\rangle$. In particular, $\hat N_{\rm pair}|C\rangle=e(C)|C\rangle$ and $\hat W|C\rangle=W(C)|C\rangle$.
\end{smdefinition}
Both $q(C)$ and $e(C)$ are nonnegative. For an independent set $I$, $\alpha(G[I])=|I|$ and $e(I)=0$, so $q(I)=M-|I|$ and $W(I)=q(I)$. For any blockade-violating configuration, $e(C)\ge1$, so $W(C)\ge U$. The auxiliary weight $W(C)$ is not the physical energy; it measures the two positive contributions that we can bound uniformly in the estimates below.

\begin{smlemma}[Energy cost at finite blockade]\label{lem:smfinite}
For $0\le c\le c_+$, define $C_0=2(\chi+1)\chi c_+^2$. The full Hamiltonian, any restriction to a subset of basis states, and any Hamiltonian obtained by setting some spin-flip matrix elements to zero satisfy
\begin{equation}
 H_U+M\ge \tfrac12\hat Q+(U-2)\hat N_{\rm pair}-C_0\mathbb I.
 \label{eq:finitebound}
\end{equation}
For $U\ge4$, this implies $H_U+M\ge \hat W/2-C_0\mathbb I$.
\end{smlemma}
\begin{proof}
First remove an endpoint of each occupied edge, continuing until the remaining configuration is independent. At most $e(C)$ removals are needed, so $\alpha(G[C])\ge |C|-e(C)$, or $|C|-\alpha(G[C])\le e(C)$. The diagonal energy therefore obeys
\begin{align}
 E_{\rm cl}(C)+M&\ge M-|C|+Ue(C)\nonumber\\
 &=q(C)-\bigl[|C|-\alpha(G[C])\bigr]+Ue(C)\nonumber\\
 &\ge q(C)+(U-1)e(C).
 \label{eq:diagfinite}
\end{align}
Next split the spin-flip transitions into two types, according to whether the flip preserves or changes $e(C)$.

\emph{Flips preserving $e$.} An addition of this type has no occupied neighbor. If there are $d_0^+$ such additions, at least $d_0^+/\chi$ can be performed simultaneously by selecting one color. They can also be added to a maximum independent set of $G[C]$. Thus
\begin{equation}
 \alpha(G[C])+d_0^+/\chi\le M,\qquad d_0^+\le\chi q(C).
\end{equation}
There are at most $n$ preserving removals. For every preserving edge from $C$ to $C'=C\cup\{v\}$, use
\begin{equation}
 2\eps|\psi_C||\psi_{C'}|
 \le\frac{|\psi_C|^2}{2\chi}+2\chi\eps^2|\psi_{C'}|^2.
\end{equation}
After summation, the absolute hopping contribution of these edges is at most
\begin{equation}
 \tfrac12\langle \hat Q\rangle+2\chi n\eps^2\norm{\psi}^2.
\end{equation}
Here and below $\langle O\rangle=\langle\psi|O|\psi\rangle$ for any operator $O$, including for unnormalized vectors.

\emph{Flips changing $e$.} A removal decreasing $e(C)$ must remove an endpoint of an occupied edge, so there are at most $2e(C)$ such removals. The number of additions is at most $n$. For an edge with $e(C')>e(C)$, use
\begin{equation}
 2\eps|\psi_C||\psi_{C'}|
 \le 2\eps^2|\psi_C|^2+\tfrac12|\psi_{C'}|^2.
\end{equation}
The total absolute hopping contribution is at most
\begin{equation}
 \langle\hat N_{\rm pair}\rangle+2n\eps^2\norm{\psi}^2.
\end{equation}
Combining the diagonal and both hopping bounds gives
\begin{align}
 \langle\psi,(H_U+M)\psi\rangle
 &\ge \langle \hat Q+(U-1)\hat N_{\rm pair}\rangle
 -\tfrac12\langle \hat Q\rangle-\langle\hat N_{\rm pair}\rangle
 -2(\chi+1)n\eps^2\norm{\psi}^2\nonumber\\
 &\ge \tfrac12\langle \hat Q\rangle+(U-2)\langle\hat N_{\rm pair}\rangle-C_0\norm{\psi}^2,
\end{align}
where $n\eps^2\le\chi c_+^2$. All counts remain upper bounds when some spin-flip matrix elements are set to zero. For $U\ge4$, $U-2\ge U/2$, which proves the final statement.
\end{proof}

\begin{smcorollary}[Weight of low-energy states]\label{cor:smweight}
For $U\ge4$, every normalized state with energy expectation at most $-M$ satisfies $\langle \hat W\rangle\le2C_0$. This holds also for restriction to a subset of basis states and Hamiltonians with some spin-flip matrix elements set to zero.
\end{smcorollary}
\begin{proof}
By Lemma~\ref{lem:smfinite}, $0\ge\langle H_U+M\rangle\ge\langle \hat W\rangle/2-C_0$.
\end{proof}

\subsection{Finite blockade: comparison of restricted ground energies}
We next show that, in the chosen drive window, the effect of violating configurations on each restricted ground energy is bounded by a size-independent quantity of order $1/U$.

\begin{smlemma}[Coupling to blockade-violating configurations]\label{lem:smcoupling}
Let $V_{\rm av}$ denote the off-diagonal block between the blockade-allowed and blockade-violating configurations (the subscript refers to the two types of configurations). On the full space or any restriction,
\begin{equation}
 \norm{V_{\rm av}}\le\eps\sqrt{2n}\le v_0,
 \qquad v_0=c_+\sqrt{2\chi}.
 \label{eq:legalillegal}
\end{equation}
\end{smlemma}
\begin{proof}
Each allowed configuration can be connected by one spin flip to at most $n$ violating configurations. An violating configuration has at most two allowed configurations connected by a single spin flip: the removed vertex must eliminate every occupied edge, so it must be an endpoint of any chosen occupied edge. Let $D=|V_{\rm av}|$ denote the matrix whose entries are the absolute values of those of $V_{\rm av}$, with rows indexed by allowed configurations. Its row and column sums are bounded by $n\eps$ and $2\eps$. For any vector $y$, Cauchy--Schwarz gives
\begin{align}
 \norm{Dy}^2
 &\le\sum_i\left(\sum_j D_{ij}\right)\left(\sum_jD_{ij}|y_j|^2\right)\nonumber\\
 &\le n\eps\sum_j\left(\sum_iD_{ij}\right)|y_j|^2
 \le 2n\eps^2\norm{y}^2.
\end{align}
Since $\norm{V_{\rm av}y}\le\norm{D|y|}$, the desired bound follows. The last inequality uses Eq.~\eqref{eq:window} and $n\le\chi M$.
\end{proof}

\begin{smlemma}[Restricted energy comparison]\label{lem:smcompare}
Let $X$ have a nonempty allowed part and satisfy $E_{X,\infty}\le -M+k_0+1$. For $d_U=U-3-C_0-k_0>0$,
\begin{equation}
 E_{X,\infty}-\frac{v_0^2}{d_U}\le E_{X,U}\le E_{X,\infty}.
 \label{eq:compare}
\end{equation}
\end{smlemma}
\begin{proof}
The allowed block is exactly $H_{X,\infty}$. The violating block $H_{X,\rm viol}$ has $e(C)\ge1$; Lemma~\ref{lem:smfinite} therefore gives
\begin{equation}
 H_{X,\rm viol}\ge(-M+U-2-C_0)\mathbb I
 \ge (E_{X,\infty}+d_U)\mathbb I.
\end{equation}
For any normalized vector $(x,y)$ in the allowed and violating blocks, $\norm{x}^2+\norm{y}^2=1$. By Lemma~\ref{lem:smcoupling}, its energy is at least
\begin{align}
 E_{X,\infty}\norm{x}^2+(E_{X,\infty}+d_U)\norm{y}^2-2v_0\norm{x}\norm{y}
 &=E_{X,\infty}+d_U\norm{y}^2-2v_0\norm{x}\norm{y}\nonumber\\
 &=E_{X,\infty}+d_U\left(\norm{y}-\frac{v_0}{d_U}\norm{x}\right)^2
 -\frac{v_0^2}{d_U}\norm{x}^2\nonumber\\
 &\ge E_{X,\infty}-\frac{v_0^2}{d_U}.
\end{align}
The opposite inequality follows by taking a normalized ground state of $H_{X,\infty}$ and extending it by zero on the violating configurations.
\end{proof}

\begin{smcorollary}[Stability of a restricted-energy crossing]\label{cor:smcross}
Suppose fixed regions $L,R$ both satisfy the hypotheses of Lemma~\ref{lem:smcompare} throughout $[c_-,c_+]$. Suppose that for a constant $g>0$,
\begin{equation}
 E_{R,\infty}(c_-)-E_{L,\infty}(c_-)\ge g,
 \qquad E_{L,\infty}(c_+)-E_{R,\infty}(c_+)\ge g.
\end{equation}
If $v_0^2/d_U<g$, the restricted energies of the finite-blockade Hamiltonian cross at some $c_*\in(c_-,c_+)$.
\end{smcorollary}
\begin{proof}
Equation~\eqref{eq:compare} implies
\begin{align}
 E_{R,U}(c_-)-E_{L,U}(c_-)&\ge g-v_0^2/d_U>0,\\
 E_{L,U}(c_+)-E_{R,U}(c_+)&\ge g-v_0^2/d_U>0.
\end{align}
The two lowest restricted eigenvalues are continuous functions of $c$ in a finite-dimensional Hilbert space. Their difference must vanish at some intermediate parameter.
\end{proof}

\section{How an energy barrier leads to a small gap}\label{sec:strip}
The following argument is useful for both graph classes. It makes precise the last two steps of the proof strategy in Sec.~\ref{sec:smroadmap}. For related bounds based on partitions of a basis-state graph, see Ref.~\cite{CrossonBowen2017}.

\begin{smdefinition}[Partition by occupation number]\label{def:smstrip}
Choose a subset $D\subseteq V$ and count how many of its vertices are occupied in each basis state:
\begin{equation}
 j(C)=|C\cap D|=\sum_{i\in D}n_i.
\end{equation}
We will take $D=B$ for the exponential class and $D=Z$ for the super-exponential class. Every spin flip changes $j$ by $0$ or $\pm1$. Choose integers $a<d$ with $d-a\ge4$. The configurations in the interval $a\le j\le d$ form the set $\mathcal S$, on which we will establish an energy barrier. Choose a threshold $J=\lfloor(a+d)/2\rfloor$ inside this interval and partition all basis states as follows:
\begin{equation}
 \begin{split}
 \mathcal S&=\{C:a\le j(C)\le d\},\\
 L&=\{C:j(C)\le J\},\qquad R=\{C:j(C)\ge J+1\},\\
 \partial L&=\{C:j(C)=J\},\qquad \partial R=\{C:j(C)=J+1\}.
 \end{split}
\end{equation}
The last two sets are the boundary configurations, namely the only basis states that can be coupled across the partition by a single spin flip. For example, with $a=1$, $d=10$, the threshold is $J=5$: the partition is between $j=5$ and $j=6$, not between spatial regions of the atomic array.

Remove the matrix elements between $L$ and $R$ to obtain the block-diagonal Hamiltonian $H^{\rm cut}=H_L\oplus H_R$. Here ``cut'' refers solely to the removal of these matrix elements. Let $E_L,E_R$ denote the lowest eigenvalues of the two blocks. The norm of the omitted off-diagonal block is
\begin{equation}
 v=\norm{P_LHP_R}.
\end{equation}
\end{smdefinition}
In the occupation basis, only the transverse field couples different configurations. Because the $\sigma_i^x$ commute on distinct sites and each has eigenvalues $\pm1$,
\begin{equation}
 v\le\eps\norm{\textstyle\sum_i\sigma_i^x}=n\eps.
 \label{eq:smcutnorm}
\end{equation}
The same bound holds at ideal blockade because the projection onto independent sets cannot increase the operator norm. We now show that, if the Hamiltonian restricted to $\mathcal S$ has sufficiently high energy, a low-energy state has very little probability near $\partial L$ and $\partial R$.

\begin{smlemma}[Decay through successive layers]\label{lem:smdecay}
At a fixed field $\eps$, suppose that the restricted Hamiltonian $H_{\mathcal S}$ is bounded below relative to a reference energy $E_*$. In order to treat configurations with different numbers of missing excitations and occupied edges, use a diagonal operator $\hat W$ with $\hat W|C\rangle=W(C)|C\rangle$ and $W(C)\ge1$ for $C\in\mathcal S$. In this lemma $\hat W$ is any diagonal weight satisfying the stated conditions. In the applications we choose it to be $\hat Q$ at ideal blockade, the operator in Definition~\ref{def:smweight} at finite blockade, or $\mathbb I$ for the super-exponential class. Let $\hat W_{\mathcal S}$ be the restriction of $\hat W$ to $\mathcal S$. Assume that there are constants $\nu>0$ (the barrier coefficient) and $g_{\rm hop}>0$ (the bound on spin-flip coupling relative to $\hat W$) satisfying the following two inequalities. In the second one, the sum is over unordered pairs $C,C'$ in $\mathcal S$ that differ by one spin flip changing $j$, and $u$ is any vector supported on $\mathcal S$:
\begin{align}
 H_{\mathcal S}-E_*&\ge \nu \hat W_{\mathcal S},\label{eq:barrier}\\
 2\eps\sum_{\substack{\{C,C'\}\subseteq\mathcal S\\ |C\triangle C'|=1,\;j(C)\ne j(C')}} |u_C||u_{C'}|
 &\le g_{\rm hop}\langle u,\hat W u\rangle
 \label{eq:active}
\end{align}
The first inequality is the energy-barrier condition: every normalized state confined to $\mathcal S$ has energy above $E_*$ by at least $\nu$ times its expectation of $\hat W$. The second bounds the magnitude of the off-diagonal coupling between different occupation numbers. The amplitudes $u_C=\langle C|u\rangle$ need not be real. Neither $\nu$ nor $g_{\rm hop}$ is a physical control parameter.

For an eigenvector $\psi$ of either $H$ or $H^{\rm cut}$ with eigenvalue $E\le E_*$, define
\begin{equation}
 \mathcal S_h=\{C:a+h\le j(C)\le d-h\},\qquad
 F_h=\sum_{C\in\mathcal S_h}W(C)|\psi_C|^2.
\end{equation}
Here $h=0,1,2,\ldots$ counts how many occupation-number layers have been removed from both ends of the interval. Thus $\mathcal S_0=\mathcal S$, $\mathcal S_1$ excludes $j=a,d$, and so on. The sum $F_h$ is a weighted probability; since $W(C)\ge1$, it is at least the ordinary probability of measuring a configuration in $\mathcal S_h$. Then, whenever the indicated sets are nonempty,
\begin{equation}
 F_{h+1}\le s_0F_h,\qquad s_0=\frac{g_{\rm hop}^2}{\nu^2+g_{\rm hop}^2}<1.
 \label{eq:decay}
\end{equation}
In particular, for $h_*=\lfloor(d-a)/2\rfloor-1$, the ordinary probability on the two layers adjacent to the cut satisfies
\begin{equation}
 \norm{\psi_{\partial L}}^2+\norm{\psi_{\partial R}}^2\le F_0s_0^{h_*}.
 \label{eq:smcutprob}
\end{equation}
\end{smlemma}
\begin{proof}
First, the barrier bound also holds when some spin-flip matrix elements are set to zero. Because the off-diagonal entries are nonpositive, this can be seen as follows. Let $\widetilde H$ denote the Hamiltonian with some spin-flip matrix elements set to zero. For the vector $u_{\rm abs}=\sum_C |u_C||C\rangle$ with nonnegative amplitudes,
\begin{equation}
 \langle u|\widetilde H|u\rangle\ge \langle u_{\rm abs}|H|u_{\rm abs}\rangle.
\end{equation}
The inequality follows term by term from $-2\eps\operatorname{Re}(\overline u_Cu_{C'})\ge-2\eps|u_C||u_{C'}|$. If a matrix element is omitted, its contribution on the left is zero, still no smaller than the corresponding nonpositive term on the right. Because $\hat W$ is diagonal, the latter is at least $E_*\norm{u}^2+\nu\langle u,\hat W u\rangle$. Restricting to a smaller set of configurations is also allowed. The hopping bound also survives deletion because its left-hand side is a sum of nonnegative terms.

Set $X=\mathcal S_{h+1}$ and $Y=\mathcal S_h\setminus X$. A spin flip from a configuration in $X$ to one outside $X$ necessarily reaches a configuration in $Y$. Denote by $T_{XY}$ the matrix of the absolute hopping amplitudes between these two sets, with entries $\eps$ for connected configurations and zero otherwise. In the following equations $H_X$ is the restriction of whichever Hamiltonian ($H$ or $H^{\rm cut}$) has $\psi$ as its eigenvector. The eigenvalue equation projected onto $X$ is
\begin{equation}
 (H_X-E)\psi_X=T_{XY}\psi_Y.
\end{equation}
Taking its inner product with $\psi_X$ and applying Eq.~\eqref{eq:barrier} gives
\begin{align}
 \nu F_{h+1}
 &\le \langle\psi_X,(H_X-E_*)\psi_X\rangle\nonumber\\
 &\le \langle\psi_X,(H_X-E)\psi_X\rangle
 =\langle\psi_X,T_{XY}\psi_Y\rangle
 \le |\langle\psi_X,T_{XY}\psi_Y\rangle|.
 \label{eq:smdecaylhs}
\end{align}
To estimate the last term, let $x,y$ be vectors on $X,Y$, and write their weighted squared norms as $p_x=\langle x,\hat W x\rangle$ and $p_y=\langle y,\hat W y\rangle$. For any $s>0$ take the vector $u$ with amplitudes $u_C=s|x_C|$ for $C\in X$ and $u_C=s^{-1}|y_C|$ for $C\in Y$. Every spin flip from $X$ to $Y$ changes $j$. Keeping only these terms in Eq.~\eqref{eq:active} yields
\begin{equation}
 2|\langle x,T_{XY}y\rangle|\le g_{\rm hop}(s^2p_x+s^{-2}p_y).
\end{equation}
Minimizing over $s$ (with $s^4=p_y/p_x$ if $p_x,p_y>0$) gives
\begin{equation}
 |\langle x,T_{XY}y\rangle|\le g_{\rm hop}\sqrt{p_xp_y}.
\end{equation}
If $p_x=0$ or $p_y=0$, one of the vectors vanishes because the weights are at least one, so the same bound holds. Substituting $p_x=F_{h+1}$, $p_y=F_h-F_{h+1}$ into Eq.~\eqref{eq:smdecaylhs} gives
\begin{align}
 \nu F_{h+1}&\le g_{\rm hop}\sqrt{F_{h+1}(F_h-F_{h+1})},\\
 (\nu^2+g_{\rm hop}^2)F_{h+1}&\le g_{\rm hop}^2 F_h,
\end{align}
where the second line follows by squaring and dividing by $F_{h+1}$ if it is nonzero. This proves Eq.~\eqref{eq:decay}. Iteration gives $F_h\le F_0s_0^h$. Both boundary layers lie in $\mathcal S_{h_*}$, so Eq.~\eqref{eq:smcutprob} follows from $\hat W\ge\mathbb I$.
\end{proof}

\begin{smtheorem}[Gap bound at a restricted-energy crossing]\label{thm:smbarriergap}
Suppose that, at a parameter $\eps_*$, the two restricted ground energies satisfy $E_L=E_R=E_*$. Assume the barrier and hopping bounds of Lemma~\ref{lem:smdecay}, and suppose $F_0\le F_{\max}$, where $F_{\max}$ is a common upper bound on the initial weighted probability for normalized eigenvectors of $H$ and $H^{\rm cut}$ with energy at most $E_*$. Then the full Hamiltonian obeys
\begin{equation}
 \boxed{\Delta(\eps_*)\le 2vF_{\max}\left(\frac{g_{\rm hop}^2}{\nu^2+g_{\rm hop}^2}\right)^{h_*}.}
 \label{eq:master}
\end{equation}
\end{smtheorem}
\begin{proof}
Write $H=H^{\rm cut}+V_{LR}$, with
\begin{equation}
 V_{LR}=P_LHP_R+P_RHP_L.
\end{equation}
The cut Hamiltonian is bounded below by $E_*\mathbb I$. A restricted ground state is also a trial state for the full Hamiltonian, so $E_0\le E_*$. Let $\psi$ be a normalized full ground state. By Lemma~\ref{lem:smdecay},
\begin{align}
 |\langle\psi,V_{LR}\psi\rangle|
 &\le 2v\norm{\psi_{\partial L}}\norm{\psi_{\partial R}}\nonumber\\
 &\le v\left(\norm{\psi_{\partial L}}^2+\norm{\psi_{\partial R}}^2\right)
 \le vF_{\max}s_0^{h_*}.
\end{align}
Consequently,
\begin{equation}
 E_* - vF_{\max}s_0^{h_*}\le E_0\le E_*.
 \label{eq:smground}
\end{equation}
For an upper bound on the second eigenvalue, let $\phi_L,\phi_R$ be normalized ground states of $H_L,H_R$, extended by zero to the other region. They are orthogonal eigenvectors of $H^{\rm cut}$, each with eigenvalue $E_*$. Their probability on the boundary configurations is bounded by Eq.~\eqref{eq:smcutprob}. On their two-dimensional span, the matrix of the full Hamiltonian is
\begin{equation}
 \begin{pmatrix} E_* & t_{LR}\\ \overline t_{LR} & E_*\end{pmatrix},\qquad
 t_{LR}=\langle\phi_L,H\phi_R\rangle.
\end{equation}
Since the coupling is supported on the boundary layers,
\begin{equation}
 |t_{LR}|\le v\norm{(\phi_L)_{\partial L}}\norm{(\phi_R)_{\partial R}}
 \le vF_{\max}s_0^{h_*}.
\end{equation}
By the min--max principle, the second eigenvalue of a Hermitian matrix is at most the largest energy expectation on any two-dimensional trial subspace. Applying this to the span of $\phi_L,\phi_R$ gives $E_1\le E_*+|t_{LR}|$. Combining this with Eq.~\eqref{eq:smground} proves Eq.~\eqref{eq:master}.
\end{proof}

\begin{smcorollary}[Two gap scalings]\label{cor:smscalings}
Suppose $h_*=\Theta(M)$ and $vF_{\max}$ is bounded by a polynomial in $M$. If $g_{\rm hop}/\nu=O(1)$, then $\Delta\le\exp[-\Omega(M)]$. If $g_{\rm hop}/\nu=O(M^{-1/2})$, then $\Delta\le\exp[-\Omega(M\log M)]$.
\end{smcorollary}
\begin{proof}
In the first case, $s_0\le s<1$ for an $M$-independent $s$. In the second, $s_0\le C/M$ for a fixed $C$. Taking logarithms of Eq.~\eqref{eq:master} and using $h_*=\Theta(M)$ gives the two conclusions, since $\log(vF_{\max})$ is bounded above by $O(\log M)$.
\end{proof}

\section{Proof of Theorem~\ref{thm:exp}: exponentially small gaps}\label{sec:smexp}

For $\cG_{\rm Exp}$, we count occupied vertices in $B$. The state $|A\rangle$ has occupation number zero, while a state occupying one vertex of every clique in $B$ has occupation number $r$. We choose the boundary at a small but fixed fraction of $M$. The next lemma establishes that wave functions with intermediate occupation near this boundary have energy above the lowest energy attainable using only $A$. We then show that the two restricted ground energies cross below this energy and that the barrier persists at finite blockade. Finally we apply Theorem~\ref{thm:smbarriergap}.

\subsection{Choice of occupation-number threshold and energy barrier}
To establish the barrier we need a small, size-independent fraction $\beta$ of the MIS size. We also choose the two auxiliary numbers $t_A,t_B$ of Lemma~\ref{lem:smyoung} so that the energy bound remains positive in this interval. The following explicit choices suffice:
\begin{equation}
 \beta=\frac{1}{1024bk_0^2},\quad L_0=\lfloor\beta M\rfloor,\quad J=\lfloor L_0/2\rfloor,\qquad
 t_A=1+\frac{1}{16k_0},\quad t_B=64bk_0 .
 \label{eq:smconstants}
\end{equation}
Here $L_0$ is the upper endpoint of the occupation-number interval, and $J$ is its midpoint rounded down. Define $j(C)=|C\cap B|$ on all configurations (allowed or violating), and set
\begin{equation}
 \mathcal S=\{C:1\le j(C)\le L_0\},\quad
 L=\{C:j(C)\le J\},\quad R=\{C:j(C)\ge J+1\}.
\end{equation}
The set $L$ includes all configurations supported entirely on $A$. The set $R$ contains the independent sets obtained by occupying one vertex in every clique of $B$, since $r=M-k>J$ for sufficiently large $M$. The boundary configurations have $j=J$ or $j=J+1$. The number of layers from the interval ends to the boundary, $h_*$ of Lemma~\ref{lem:smdecay}, is proportional to $M$. A flip changes $j$ by at most one.

\begin{smlemma}[Ideal-blockade barrier]\label{lem:smidealbarrier}
For all $0\le c\le c_+$ and sufficiently large $M$, let $E_A(c)$ be the ground energy in the subspace with all vertices in $B$ unoccupied. Then
\begin{equation}
 H_{\mathcal S,\infty}-E_A(c)\ge \nu_0\hat Q+\tfrac14\mathbb I,
 \qquad \nu_0=1-t_A^{-1}-b/t_B>0.
 \label{eq:idealbarrier}
\end{equation}
Here $q(I)=M-|I|$ and $\hat Q\ge\mathbb I$ on the allowed configurations in the barrier region.
\end{smlemma}
\begin{proof}
The choices in Eq.~\eqref{eq:smconstants} give
\begin{align}
 \nu_0=1-t_A^{-1}-b/t_B&=\frac{1}{16k_0+1}-\frac{1}{64k_0}
 =\frac{48k_0-1}{64k_0(16k_0+1)}>0,\\
 t_A+t_B\beta&=1+\frac1{8k_0}.
\end{align}
In the barrier region, $j\ge1$ and hence $q\ge1$. By Lemma~\ref{lem:smcounts}, the addition term in Eq.~\eqref{eq:young} is at most $(1-\nu_0)(q-1)$, whereas the removal term is at most
\begin{equation}
 \eps^2(t_A d_A^-+t_Bd_B^-)\le \frac{c^2}{M}(t_AM+t_B\beta M)=c^2\left(1+\frac1{8k_0}\right).
\end{equation}
Lemma~\ref{lem:smyoung} therefore implies
\begin{equation}
 H_{\mathcal S,\infty}+M\ge
 \nu_0\hat Q+\left[1-\nu_0-c^2\left(1+\frac1{8k_0}\right)\right]\mathbb I.
 \label{eq:stripideal}
\end{equation}
In the subspace with all vertices in $B$ unoccupied the $M$ vertices are independent spins with single-spin matrix $\bigl(\begin{smallmatrix}0&-\eps\\-\eps&-1\end{smallmatrix}\bigr)$. Thus
\begin{equation}
 E_A(c)=-\frac M2(1+\sqrt{1+4c^2/M}),\qquad
 E_A(c)+M\le -c^2+\frac{c^4}{M}.
 \label{eq:EA}
\end{equation}
The inequality follows from $\sqrt{1+x}\ge1+x/2-x^2/8$ for $x\ge0$, by Taylor's theorem. Subtracting Eq.~\eqref{eq:EA} from Eq.~\eqref{eq:stripideal} gives
\begin{align}
 H_{\mathcal S,\infty}-E_A(c)
 &\ge \nu_0\hat Q+\left[1-\nu_0-\frac{c^2}{8k_0}-\frac{c^4}{M}\right]\mathbb I\nonumber\\
 &\ge \nu_0\hat Q+\left[\frac34-\nu_0-\frac{4k_0^2}{M}\right]\mathbb I
 \ge \nu_0\hat Q+\tfrac14\mathbb I,
\end{align}
since $c_+^2=2k_0$ and $0<\nu_0<1/(16k_0)$. The last bound is uniform throughout the drive window for sufficiently large $M$.
\end{proof}

\subsection{Crossing of the restricted ground energies}

\begin{smlemma}[Trial energy with excitations only in $B$]\label{lem:smpureB}
In the independent-set subspace with all vertices in $A$ unoccupied, the product of the clique ground states has energy
\begin{equation}
 E_B(c)=-\frac12\sum_{i=1}^{r}(1+\sqrt{1+4m_i\eps^2}),\qquad
 E_B(c)+M\le k-2c^2+O(M^{-1}).
 \label{eq:EB}
\end{equation}
For the right region of Sec.~\ref{sec:smexp},
\begin{equation}
 E_{R,\infty}(c)\le E_B(c)+\exp[-\Omega(M\log M)],
 \label{eq:smpureBproj}
\end{equation}
uniformly for $0\le c\le c_+$.
\end{smlemma}
\begin{proof}
Each clique has only its vacuum $|0\rangle$ (no occupied vertices) and its $m_i$ one-excitation states $|v\rangle$ (only vertex $v$ occupied) as allowed configurations. Define $|s_i\rangle=m_i^{-1/2}\sum_v|v\rangle$. The restriction to the span of $|0\rangle,|s_i\rangle$ is
\begin{equation}
 \begin{pmatrix}0&-\sqrt{m_i}\eps\\-\sqrt{m_i}\eps&-1\end{pmatrix}.
\end{equation}
The remaining $m_i-1$ states orthogonal to the symmetric one-excitation state have energy $-1$. The ground energy is $\lambda_i=(-1-\sqrt{1+4m_i\eps^2})/2$. Because distinct cliques have no edges between them, their product gives $E_B=\sum_i\lambda_i$. Using $2\le m_i\le b$ and $r=M-k$,
\begin{align}
 E_B+M
 &=k-\eps^2\sum_i m_i+O(r\eps^4)\nonumber\\
 &\le k-2r\eps^2+O(M\eps^4)\nonumber\\
 &=k-2c^2+O(M^{-1}).
\end{align}
For the projection estimate, write the normalized clique ground state as $a_i|0\rangle+b_i|s_i\rangle$. The first row of the eigenvalue equation gives $\lambda_i a_i=-\sqrt{m_i}\eps b_i$. Since $|\lambda_i|\ge1$,
\begin{equation}
 p_i=|a_i|^2=\frac{m_i\eps^2}{\lambda_i^2+m_i\eps^2}\le m_i\eps^2\le \frac{bc_+^2}{M}.
\end{equation}
The clique occupations are independent in the product state $\phi_B$. A configuration with $j\le J$ has at least $r-J$ empty cliques. Let $p_{\rm disc}$ denote the probability outside $R$, which is removed when projecting the state onto $R$. By summing over possible sets of empty cliques, we obtain
\begin{align}
 p_{\rm disc}=\norm{P_L\phi_B}^2
 &\le\sum_{s=r-J}^{r}\binom{r}{s}(bc_+^2/M)^s\nonumber\\
 &\le 2^r(bc_+^2/M)^{r-J}=\exp[-\Omega(M\log M)],
\end{align}
for sufficiently large $M$, using $r-J=\Theta(M)$. For the normalized projection $\widetilde\phi_B=P_R\phi_B/\norm{P_R\phi_B}$,
\begin{equation}
 \norm{\widetilde\phi_B-\phi_B}^2=2(1-\sqrt{1-p_{\rm disc}})\le2p_{\rm disc}.
\end{equation}
The change in energy is bounded by $2\norm{H_\infty}\norm{\widetilde\phi_B-\phi_B}$, since both states are normalized. Using $\norm{H_\infty}\le M+n\eps=O(M)$, this error is super-exponentially small. The variational principle on $R$ proves Eq.~\eqref{eq:smpureBproj}.
\end{proof}

\begin{smlemma}[Crossing in the exponential-gap class]\label{lem:smexpcross}
For sufficiently large $M$ and a size-independent lower bound on $U$, both at ideal and finite blockade the restricted energies cross at a parameter $c_*\in(c_-,c_+)$. The common energy satisfies $E_*\le E_A(c_*)\le-M$.
\end{smlemma}
\begin{proof}
At $c_-$, the set $R$ excludes the configuration $A$, so $\hat Q\ge\mathbb I$ on its allowed space. Equation~\eqref{eq:smcolorop} and the trial configuration $A$ yield
\begin{equation}
 E_{R,\infty}(c_-)+M\ge\tfrac12-2\chi c_-^2=\tfrac14,
 \qquad E_{L,\infty}(c_-)+M\le0.
\end{equation}
At $c_+$ we bound $E_{L,\infty}$ using Eq.~\eqref{eq:young}. For $j\ge1$, the diagonal minus the addition contribution obeys $q-(1-\nu_0)(q-1)\ge0$. For $j=0$ it obeys $q-t_A^{-1}q-(b/t_B)\max(q-1,0)\ge\nu_0 q\ge0$. Throughout $L$ the removal contribution is at most $c_+^2(t_A+t_B\beta)$. Hence
\begin{equation}
 E_{L,\infty}(c_+)+M\ge -c_+^2(t_A+t_B\beta)=-2k_0-\tfrac14.
 \label{eq:leftbound}
\end{equation}
By Lemma~\ref{lem:smpureB},
\begin{equation}
 E_{R,\infty}(c_+)+M\le k-2c_+^2+O(M^{-1})\le-3k_0+O(M^{-1}).
\end{equation}
The ordering has reversed: $E_{L,\infty}(c_+)-E_{R,\infty}(c_+)\ge k_0-1/4-O(M^{-1})\ge1/4$ for large $M$. Continuity gives an ideal-blockade crossing.

For finite blockade, both regions contain allowed trial configurations of energy at most $-M+k_0$: $A$ on the left and an independent set supported entirely on $B$ of size $r$ on the right. Their restricted energies therefore satisfy Lemma~\ref{lem:smcompare}. For $U$ such that $v_0^2/d_U<1/8$, Corollary~\ref{cor:smcross} transfers the opposite orderings to finite blockade. The set $L$ contains the subspace with all vertices in $B$ unoccupied, and its trial energy is unaffected by any edge penalty. At either crossing, $E_*=E_L\le E_A(c_*)\le-M$.
\end{proof}

\subsection{Extension of the barrier to finite blockade}

\begin{smlemma}[Barrier on the full configuration space]\label{lem:smfinitebarrier}
For the barrier region of Sec.~\ref{sec:smexp}, suppose $E\le E_A(c)$, $U\ge2(C_0+2)$ and $U\ge16v_0^2$. Then
\begin{equation}
 H_{\mathcal S,U}-E\ge\nu \hat W_{\mathcal S},\qquad \nu=\min\{\nu_0,1/4\}>0.
 \label{eq:barrierfinite}
\end{equation}
\end{smlemma}
\begin{proof}
Decompose the barrier region into its allowed and violating configurations. Write $\hat W_{\rm allow}$ and $\hat W_{\rm viol}$ for the corresponding restrictions of the diagonal operator $\hat W$, and $H_{\mathcal S,\rm viol}$ for the Hamiltonian restricted to the violating configurations. On the allowed block, $\hat W=\hat Q$, so Lemma~\ref{lem:smidealbarrier} gives
\begin{equation}
 H_{\mathcal S,\infty}-E\ge\nu_0 \hat W_{\rm allow}+\tfrac14\mathbb I.
\end{equation}
On the violating block, $E\le-M$ and $e\ge1$. Lemma~\ref{lem:smfinite} implies
\begin{align}
 H_{\mathcal S,\rm viol}-E
 &\ge\tfrac12\hat Q+(U-2)\hat N_{\rm pair}-C_0\mathbb I\nonumber\\
 &\ge\tfrac12(\hat Q+U\hat N_{\rm pair})=\tfrac12 \hat W_{\rm viol},
\end{align}
because $(U/2-2)e\ge C_0$ when $U\ge2(C_0+2)$. For a vector $(x,y)$, where $x$ and $y$ are its components on the allowed and violating configurations, respectively, Lemma~\ref{lem:smcoupling} gives
\begin{align}
 2|\langle x,V_{\rm av}y\rangle|
 &\le 2v_0\norm{x}\norm{y}\nonumber\\
 &\le \tfrac14\norm{x}^2+4v_0^2\norm{y}^2
 \le \tfrac14\norm{x}^2+\tfrac14\langle y,\hat W_{\rm viol}y\rangle.
\end{align}
The last step uses $\hat W_{\rm viol}\ge U\mathbb I$ and $U\ge16v_0^2$. The extra constant $1/4$ in the allowed barrier absorbs the first term, while half the violating barrier absorbs the second. Combining the block estimates gives
\begin{align}
 \langle (x,y),(H_{\mathcal S,U}-E)(x,y)\rangle
 &\ge\nu_0\langle x,\hat W_{\rm allow}x\rangle+\tfrac14\langle y,\hat W_{\rm viol}y\rangle\nonumber\\
 &\ge\nu\langle (x,y),\hat W(x,y)\rangle.
\end{align}
\end{proof}

\subsection{Control of hopping and completion of the gap proof}

\begin{smlemma}[Weighted hopping bound]\label{lem:smhopping}
For any vector $u$ supported in the barrier region of Sec.~\ref{sec:smexp}, the absolute hopping contributions satisfy Eq.~\eqref{eq:active} with $g_{\rm hop}=2c_+\chi$ at ideal blockade (weight $\hat Q$). For finite blockade with $U\ge4$ (weight $\hat W$), the same bound holds with
\begin{equation}
 g_{\rm hop}=2\eps\sqrt{\chi n}+2\eps\sqrt{2n/U}
 \le 2c_+\bigl(\chi+\sqrt{2\chi/U}\bigr)=O(1).
 \label{eq:smhopconstant}
\end{equation}
\end{smlemma}
\begin{proof}
It is enough to bound all hopping within the barrier region, including edges preserving $j$. For any collection of spin-flip transitions, count each pair once, from $C$ to $C'=C\cup\{i\}$ (adding an excitation). Let $d^+(C)$ and $d^-(C)$ count additions and removals among these transitions. Cauchy--Schwarz gives
\begin{align}
 2\eps\sum_{C\to C'}|u_C||u_{C'}|
 &\le 2\eps\sqrt{\left(\sum_C d^+(C)|u_C|^2\right)
                  \left(\sum_{C'}d^-(C')|u_{C'}|^2\right)}.
 \label{eq:smcsedges}
\end{align}
At ideal blockade, $d^+\le\chi q$ by Lemma~\ref{lem:smcounts}, and $d^-\le n$. Since $\hat Q\ge\mathbb I$ in the barrier region,
\begin{equation}
 2\eps\sum_{I\to I'}|u_I||u_{I'}|
 \le 2\eps\sqrt{\chi n\langle u,\hat Q u\rangle\norm{u}^2}
 \le2c_+\chi\langle u,\hat Q u\rangle.
\end{equation}
For the full Hamiltonian, split the pairs connected by a spin flip according to whether they preserve $e(C)$, as in Lemma~\ref{lem:smfinite}. In the barrier region, $\hat W\ge\mathbb I$ because allowed configurations have $q\ge1$ and violating ones have $e\ge1$. For preserving edges, $d^+\le\chi q$ and $d^-\le n$, so
\begin{align}
 2\eps\sum_{\rm preserving}|u_C||u_{C'}|
 &\le 2\eps\sqrt{\chi n\langle u,\hat Q u\rangle\norm{u}^2}
 \le2\eps\sqrt{\chi n}\langle u,\hat W u\rangle.
\end{align}
For changing edges, $d^+\le n$ and $d^-\le2e(C')$. Since $U\hat N_{\rm pair}\le \hat W$,
\begin{align}
 2\eps\sum_{\rm changing}|u_C||u_{C'}|
 &\le 2\eps\sqrt{2n\langle u,\hat N_{\rm pair} u\rangle\norm{u}^2}
 \le2\eps\sqrt{2n/U}\langle u,\hat W u\rangle.
\end{align}
Adding the two estimates proves Eq.~\eqref{eq:smhopconstant}.
\end{proof}

\begin{proof}[Proof of Theorem~\ref{thm:exp}]
At the crossing of Lemma~\ref{lem:smexpcross}, the barrier region has $h_*=\Theta(M)$ and $v\le n\eps_*=O(\sqrt M)$. We now collect the estimates needed in Theorem~\ref{thm:smbarriergap}:
\begin{center}
\begin{tabular}{ccccc}
Blockade & Weight & Barrier coefficient & Hopping coefficient & Initial weight bound $F_{\max}$\\ \hline
Ideal & $\hat Q$ & $\nu_0$ & $2c_+\chi$ & $M$\\
Finite & $\hat W$ & $\min(\nu_0,1/4)$ & Eq.~\eqref{eq:smhopconstant} & $2C_0$
\end{tabular}
\end{center}
The ideal barrier is Lemma~\ref{lem:smidealbarrier}, since $E_*\le E_A(c_*)$. The finite barrier is Lemma~\ref{lem:smfinitebarrier}. Both hopping bounds are given in Lemma~\ref{lem:smhopping}. The ideal weight bound follows from $\hat Q\le M\mathbb I$, and the finite one follows from Corollary~\ref{cor:smweight} since $E_*\le-M$; the corollary also applies to the cut Hamiltonian.

In either case, $g_{\rm hop}/\nu=O(1)$, with constants independent of $M$ and the $A$--$B$ edges. Thus Corollary~\ref{cor:smscalings} gives
\begin{equation}
 \Delta_{\min}\le\Delta(\eps_*)\le\exp[-\Omega(M)]=\exp[-\Omega(n)],
 \qquad \eps_*=c_*/\sqrt M=\Theta(n^{-1/2}).
\end{equation}
All bounds at finite blockade hold uniformly when $U\ge U_0$, where a sufficient choice combining the energy comparison and barrier conditions is
\begin{equation}
 U_0=\max\{4,\,4+C_0+k_0+8v_0^2,\,2(C_0+2),\,16v_0^2\}.
 \label{eq:smthreshold}
\end{equation}
For example, for $b=3,k_0=1$ we have $\chi=4$, $c_+^2=2$, $C_0=80$, and $v_0^2=16$, so $U_0=256$ suffices. No limit $U\to\infty$ is required.
\end{proof}

\prlhead{Annealing paths}
The result extends to continuous changes of the penalties in the positive-detuning region. Suppose $c(t)=\sqrt M\,\eps(t)$ crosses from $c_+$ to $c_-$ on an interval where $c(t)\in[c_-,c_+]$ and $\min U_{ij}(t)\ge U_0$. The endpoint orderings in Lemma~\ref{lem:smexpcross} and Corollary~\ref{cor:smcross} hold uniformly in the penalties, so the restricted energies must coincide at some intermediate time. The barrier and hopping bounds are likewise uniform there. The physical gap is $\delta(t)\Delta_{U(t)}(\eps(t))$. For a fixed continuous control path with $\delta(T)>0$, $\Omega(t)>0$ before $T$, $\Omega(T)=0$, and $\min V_{ij}/\delta(T)\ge U_0+\eta$ for a fixed $\eta>0$, this window is crossed near $T$ for sufficiently large $n$. The factor $\delta(t)$ is then bounded independently of $n$.

\section{Proof of Theorem~\ref{thm:super}: super-exponentially small gaps}\label{sec:smsuper}

\prlhead{Proof roadmap}
In Definition~\ref{def:super}, $Z\subseteq A$ is a large set of independent vertices that share exactly the same neighbors. If even one vertex in $Z$ is occupied, no common neighbor can be occupied at ideal blockade. A state that empties a substantial fraction of $Z$ while leaving some vertices of $Z$ occupied therefore loses many excitations without gaining any on the common neighbors. We use this energy cost to obtain a barrier proportional to the system size. The proof below also bounds the cost when blockade is finite.

\subsection{Occupation of $Z$ and crossing of the restricted energies}
Write $z_0=|Z|$, and denote the vertices outside $Z$ and its neighbor set by $C_Z=V\setminus(Z\cup N(Z))$ to distinguish it from an occupied configuration $C$. By Definition~\ref{def:super}, $z_0\ge4\chi|C_Z|$, and all edges from $Z$ go to $N(Z)\subseteq B$. Since $A\setminus Z$ is an MIS of $G[C_Z]$ (otherwise we could enlarge $A$),
\begin{equation}
 M_Z:=\alpha(G[C_Z])=M-z_0,\qquad
 M=z_0+M_Z\le z_0+|C_Z|\le\left(1+\frac{1}{4\chi}\right)z_0.
 \label{eq:smzsize}
\end{equation}
Hence $z_0=\Theta(M)$. Set
\begin{equation}
 j(C)=|C\cap Z|,\qquad
 \mathcal S=\{C:\lceil z_0/4\rceil\le j(C)\le\lfloor3z_0/4\rfloor\}.
\end{equation}
For consistency with the previous proof, call the set containing the MIS $L$ and the other set $R$. Here $L$ has the larger occupation of $Z$:
\begin{equation}
 L=\{C:j(C)>\lfloor z_0/2\rfloor\},\qquad
 R=\{C:j(C)\le\lfloor z_0/2\rfloor\}.
\end{equation}
The occupation-number partition is the one in Definition~\ref{def:smstrip}, with the names $L$ and $R$ interchanged. The barrier region has width $\Theta(M)$ and one flip changes $j$ by at most one.

\begin{smlemma}[Crossing in the super-exponential subclass]\label{lem:smsupercross}
At both ideal and sufficiently strong finite blockade, the restricted energies for the above cut cross at some $c_*\in(c_-,c_+)$ for sufficiently large $M$. The common energy satisfies $E_*\le-M$.
\end{smlemma}
\begin{proof}
At $c_-$ the allowed space in $R$ does not contain $A$, so $\hat Q\ge\mathbb I$ on that space. Equation~\eqref{eq:smcolorop} gives
\begin{equation}
 E_{R,\infty}(c_-)+M\ge\frac12-2\chi c_-^2=\frac14,
 \qquad E_{L,\infty}(c_-)+M\le0,
\end{equation}
where the second inequality uses $A$ as a trial configuration.

At $c_+$, consider the allowed configurations in $L$. They have at least one occupied vertex in $Z$, so all vertices in the common neighbor set $N(Z)$ must be empty. Thus $H_{L,\infty}$ is a restriction to a subset of basis states of the sum of the independent-set Hamiltonian on $G[C_Z]$ and $z_0$ isolated spins. A restriction to a subset of basis states cannot lower the ground energy. Corollary~\ref{cor:smcolor} and the exact single-spin energy $\lambda=(-1-\sqrt{1+4\eps^2})/2$ give
\begin{align}
 E_{L,\infty}(c)&\ge E_0(H_\infty(G[C_Z]))+z_0\lambda\nonumber\\
 &\ge -M_Z-\chi|C_Z|\eps^2-z_0-z_0\eps^2\nonumber\\
 &=-M-(\chi|C_Z|+z_0)\eps^2\nonumber\\
 &\ge -M-\frac54c^2 .\label{eq:superleft}
\end{align}
The second line uses $\sqrt{1+4\eps^2}\le1+2\eps^2$; the last uses $\chi|C_Z|\le z_0/4$ and $z_0\le M$.

The subspace with all vertices in $A$ unoccupied is contained entirely in $R$ because $Z\subseteq A$. Therefore no projection of its clique product trial state is required. By Eq.~\eqref{eq:EB},
\begin{equation}
 E_{R,\infty}(c)+M\le k-2c^2+O(M^{-1}).
\end{equation}
In particular, at $c_+^2=2k_0$,
\begin{align}
 E_{L,\infty}(c_+)+M&\ge-\tfrac52 k_0,\\
 E_{R,\infty}(c_+)+M&\le-3k_0+O(M^{-1}).
\end{align}
Thus $E_{L,\infty}(c_+)-E_{R,\infty}(c_+)\ge k_0/2-O(M^{-1})\ge1/4$ for large $M$. The opposite orderings at $c_-$ and $c_+$ establish the ideal crossing.

For finite blockade, the allowed trial configurations $A$ and an independent set supported entirely on $B$ of size $r$ again satisfy the hypotheses of Corollary~\ref{cor:smcross}. The same choice of $U_0$ as in Eq.~\eqref{eq:smthreshold} ensures $v_0^2/d_U<1/8$, so the crossing persists. At either crossing, $E_*=E_L\le-M$ since $A\in L$.
\end{proof}

\subsection{An extensive barrier and the final bound}

\begin{smlemma}[Extensive energy barrier]\label{lem:smsuperbarrier}
For the barrier region defined above, at both ideal blockade and finite blockade with $U>1$, its diagonal energy is bounded below by $-M+z_0/4$. Consequently, for $E\le-M$ and sufficiently large $M$,
\begin{equation}
 H_{\mathcal S,U}-E\ge\frac{z_0}{8}\mathbb I.
 \label{eq:highbarrier}
\end{equation}
The same bound holds for $H_{\mathcal S,\infty}$.
\end{smlemma}
\begin{proof}
At ideal blockade, any independent set $I$ in the barrier region occupies $j\ge1$ vertices in $Z$. It cannot occupy any vertex in $N(Z)$. Thus
\begin{equation}
 |I|\le M_Z+j,\qquad
 M-|I|\ge z_0-j\ge z_0/4.
\end{equation}
For finite blockade, take any configuration $C$ in the barrier region and put $d_C=|C\cap N(Z)|$. Each of these $d_C$ occupied vertices has $j$ occupied neighbors in $Z$, contributing at least $Uj$ in interaction energy. Remove all of them to obtain $C_1=C\setminus N(Z)$. The change in diagonal energy satisfies
\begin{equation}
 E_{\rm cl}(C)-E_{\rm cl}(C_1)\ge (Uj-1)d_C\ge0,
\end{equation}
where any additional edges removed give nonnegative contributions. If any occupied edges remain, they lie in $G[C_Z]$. Remove one endpoint of each remaining occupied edge until the configuration $I$ is independent. Each removal decreases the diagonal energy by at least $U-1>0$. No vertex of $Z$ is removed. Hence
\begin{equation}
 E_{\rm cl}(C)\ge E_{\rm cl}(I)=-|I|\ge-M_Z-j\ge-M+z_0/4.
\end{equation}
This proves the diagonal bound in the full Hilbert space, including violating configurations.

The hopping term on the full configuration space has norm $n\eps\le\chi c_+\sqrt M$. A restriction to a subset of basis states cannot increase its norm. Using $z_0=\Theta(M)$ and $E\le-M$ gives
\begin{equation}
 H_{\mathcal S,U}-E\ge(z_0/4-n\eps)\mathbb I
 \ge(z_0/8)\mathbb I
\end{equation}
for sufficiently large $M$. The argument is unchanged for the allowed space.
\end{proof}

\begin{proof}[Spectral part of Theorem~\ref{thm:super}]
Use the crossing from Lemma~\ref{lem:smsupercross}, and take $\hat W=\mathbb I$ and $\nu=z_0/8=\Theta(M)$ in Lemma~\ref{lem:smdecay}. For any $u$ in the barrier region, each basis state has at most $n$ other basis states connected to it by a single spin flip. Therefore
\begin{align}
 2\eps_*\sum_{\{C,C'\}\,\mathrm{changing}\,j}|u_C||u_{C'}|
 &\le\eps_*\sum_{\{C,C'\}\,\mathrm{changing}\,j}(|u_C|^2+|u_{C'}|^2)\nonumber\\
 &\le n\eps_*\norm{u}^2.
\end{align}
Thus $g_{\rm hop}=n\eps_*=O(\sqrt M)$, $F_{\max}=1$, and $v\le n\eps_*$. By Lemma~\ref{lem:smdecay},
\begin{equation}
 s_0=\frac{(n\eps_*)^2}{(z_0/8)^2+(n\eps_*)^2}=O(M^{-1}).
\end{equation}
Since $h_*=\Theta(M)$, Theorem~\ref{thm:smbarriergap} gives
\begin{align}
 \Delta_{\min}\le\Delta(\eps_*)
 &\le2n\eps_*s_0^{h_*}\nonumber\\
 &\le 2\chi c_+\sqrt M\,(C_2/M)^{h_*}\nonumber\\
 &\le\exp[-\Omega(M\log M)]=\exp[-\Omega(n\log n)],
\end{align}
where $C_2$ is a positive constant independent of $M$ such that $s_0\le C_2/M$ for sufficiently large $M$. This proves the bound at $\eps_*=\Theta(n^{-1/2})$, at ideal and sufficiently strong finite blockade.
\end{proof}

\section{Classical hardness of the super-exponential subclass}\label{sec:smhard}
The logical part of the reduction is identical to Lemmas~\ref{lem:constraints} and~\ref{lem:logic} in the main text. The only change is the completion of the logical graph into a graph with a macroscopic set of vertices having identical neighborhoods.

\begin{smlemma}[Completing the graph]\label{lem:padding}
Suppose $\Phi$ is a list of $t\ge1$ exactly-one constraints with a unique satisfying assignment. For any nonnegative integer $\ell$, the graph constructed below belongs to $\cG_{\rm Exp}(3,1)$, has $16t+3\ell+1$ vertices, and its unique MIS determines the assignment.
\end{smlemma}
\begin{proof}
Use the logical graph $\Gamma$ of Lemma~\ref{lem:logic}. Complete each $f_i$ to a triangle $\{f_i,p_i,q_i\}$ as in Lemma~\ref{lem:bounded}. Add $\ell$ disjoint copies of $K_2$, and an independent set $Z$ of $t+\ell+1$ vertices. Connect every vertex of $Z$ to all $p_i,q_i$ and to both vertices of each new $K_2$, but to no vertex of $\Gamma$. There are no other new edges.

By Lemma~\ref{lem:logic}, $\Gamma$ has a unique MIS $J$ with $|J|=4t$. For an independent set $I$ of the completed graph with $I\cap Z=\varnothing$, the partition into $5t$ triangles and $\ell$ edges gives
\begin{equation}
 |I|\le5t+\ell<5t+\ell+1=|Z\cup J|.
\end{equation}
Thus every MIS intersects $Z$. Selecting one vertex of $Z$ excludes every added vertex outside $Z$ and $\Gamma$. It follows that all of $Z$ can be selected and that the remaining part of any MIS must be the unique MIS $J$ of $\Gamma$. Therefore $A=Z\cup J$ is the unique MIS, of size $M=5t+\ell+1$.

The residual structure follows from Lemma~\ref{lem:bounded}: the two original triangles per constraint leave two $K_2$ blocks, and the three completed $f_i$ triangles leave two $K_2$ blocks and one $K_3$. All consistency edges and $e_i f_i$ edges are removed, and the $\ell$ new edges remain. Hence
\begin{equation}
 \begin{split}
 G[V\setminus A]&=(4t+\ell)K_2\sqcup tK_3,\\
 r&=5t+\ell,\qquad M-r=1,
 \end{split}\label{eq:constructed}
\end{equation}
which proves membership in $\cG_{\rm Exp}(3,1)$. The vertex count is
\begin{equation}
 n=9t+6t+2\ell+(t+\ell+1)=16t+3\ell+1.
\end{equation}
Finally, $J=A\cap V(\Gamma)$ determines the satisfying assignment.
\end{proof}

\begin{smcorollary}[Reduction to the super-exponential subclass]\label{cor:smsuperhard}
For fixed $b\ge3$ and $k_0\ge1$, there is a deterministic polynomial-time reduction from circuits with a unique satisfying input to graphs in $\cG_{\rm SupExp}(b,k_0)$ whose MIS determines that input.
\end{smcorollary}
\begin{proof}
Convert the circuit to constraints by Lemma~\ref{lem:constraints}. In Lemma~\ref{lem:padding}, take $\ell=\max\{200,36(b+1)\}t$. All vertices of $Z$ have the same neighborhood, and $V\setminus(Z\cup N(Z))=V(\Gamma)$. In particular,
\begin{equation}
 |Z|=t+\ell+1\ge4(b+1)\,9t=4(b+1)|V(\Gamma)|.
\end{equation}
Equation~\eqref{eq:constructed} gives the remaining conditions of Definition~\ref{def:super}. The graph has $O(t)$ vertices for fixed $b$ and at most $O(t^2)$ edges. Its construction takes polynomial time and uses no satisfying assignment.
\end{proof}

\begin{proof}[Classical part of Theorem~\ref{thm:super}]
Assume a deterministic polynomial-time MIS search algorithm for the promised class $\cG_{\rm SupExp}(3,1)$. Apply the Valiant--Vazirani isolation procedure~\cite{ValiantVazirani1986} to any input circuit $F$ with $d$ free bits. With probability at least $1/(8d)$ on satisfiable inputs, the isolated circuit has a unique satisfying input. Corollary~\ref{cor:smsuperhard} then constructs a graph in the promised class, and the MIS algorithm yields a satisfying input of $F$. Run the algorithm with a polynomial time limit and verify any decoded input on $F$, so unsatisfiable circuits are never accepted, including when a graph is outside the promise. As in the proof of Theorem~\ref{thm:hard}, $O(d)$ independent trials give a randomized polynomial-time algorithm with one-sided error for circuit satisfiability. Hence $\mathsf{NP}=\mathsf{RP}$.
\end{proof}

\section{Polynomial-time MIS search}\label{sec:easyproofs}

\subsection{Graphs with $b=2$: proof of Theorem~\ref{thm:easy}}
The following algorithm recovers the unknown partition $(A,B)$ by repeatedly marking vertices that must belong to $A$ or $B$. The key is that each correctly guessed vertex increases an difference between two counts, which bounds how many correct guesses can be made before all pairs are identified.

\begin{smdefinition}[Propagation rules]\label{def:smprop}
For a graph in $\cG_{\rm Exp}(2,k_0)$, maintain sets $K,T$ of vertices marked as belonging to $A,B$, respectively. Start from $K=T=\varnothing$ and add guessed vertices to $K$. After each guess, repeat the following updates to a fixed point (neither set changes further):
\begin{equation}
 \begin{split}
 T&\leftarrow T\cup N(K),\\
 K&\leftarrow K\cup\bigcup_{xy\in E(G[T])}\bigl(N(\{x,y\})\setminus\{x,y\}\bigr).
 \end{split}
 \label{eq:smprop}
\end{equation}
Reject a branch if $K\cap T\ne\varnothing$.
\end{smdefinition}
Both updates preserve $K\subseteq A$ and $T\subseteq B$ if every guessed vertex belongs to the true MIS. The first uses independence of $A$; the second uses the fact that any edge contained in $B$ is a complete component of $G[B]$. Such an edge has no neighbor in $B$ outside its two endpoints. The process terminates in polynomial time, because every update that changes either set marks at least one new vertex.

\begin{smlemma}[Number of correct guesses]\label{lem:smguess}
If every guessed vertex belongs to the true MIS, after at most $k=M-r\le k_0$ guesses of vertices in $A$, all vertices of $B$ are marked.
\end{smlemma}
\begin{proof}
At a fixed point let $f$ denote the number of blocks of $B$ with both vertices marked in $T$. Since $T$ starts empty and gains vertices only through the first rule of Eq.~\eqref{eq:smprop}, every marked vertex of $B$ is adjacent to a vertex of $K$. Moreover, every neighbor of $K$ is marked. Thus when all guesses are correct, at a fixed point,
\begin{equation}
 T=N(K)\subseteq B.
\end{equation}
The difference $|K|-f$ counts the number of marked MIS vertices minus the number of completely marked pairs. We use it to bound the number of guesses. If $f<r$, take one unmarked vertex from each unfinished block. The resulting set $S\subseteq B$ is independent and satisfies
\begin{equation}
 |S|=r-f,\qquad N_A(S)\subseteq A\setminus K.
\end{equation}
By Eq.~\eqref{eq:smhall},
\begin{equation}
 r-f+1\le |N_A(S)|\le M-|K|,
 \qquad|K|-f\le k-1.
 \label{eq:smpotupper}
\end{equation}
Now guess any vertex of $A\setminus K$ and propagate to a new fixed point $(K',T')$, with $f'$ fully identified blocks. Such a vertex exists if $f<r$, by Eq.~\eqref{eq:smpotupper}. If $f'=f$, then $|K'|-|K|\ge1$, so $(|K'|-f')-(|K|-f)\ge1$.

If $f'>f$, choose from each newly completed block a vertex that was unmarked before the guess. These chosen vertices form an independent set $S'$ of size $f'-f$. Since they were unmarked before the guess, they have no neighbor in $K$. Since their blocks are now fully marked, the second rule of Eq.~\eqref{eq:smprop} places all their $A$ neighbors in $K'$. Therefore
\begin{equation}
 N_A(S')\subseteq K'\setminus K,\qquad
 |K'|-|K|\ge |N_A(S')|\ge f'-f+1.
\end{equation}
Consequently,
\begin{equation}
 (|K'|-f')-(|K|-f)=(|K'|-|K|)-(f'-f)\ge1.
\end{equation}
Starting from $|K|-f=0$, each correct guess increases this difference by at least one. If $k$ guesses have been made, $|K|-f\ge k$, which by Eq.~\eqref{eq:smpotupper} is impossible unless $f=r$. In that case $T=B$.
\end{proof}

\begin{proof}[Proof of Theorem~\ref{thm:easy}]
Enumerate all ordered lists of at most $k_0$ guessed vertices (including the empty list). Apply Definition~\ref{def:smprop} after each guess and discard inconsistent branches. For each integer $k\in\{1,\ldots,k_0\}$, compute the candidate sizes from $n=M+2r$ and $M-r=k$:
\begin{equation}
 M=\frac{n+2k}{3},\qquad r=\frac{n-k}{3}.
\end{equation}
Discard invalid integer counts. Retain the candidate $V\setminus T$ if it is independent of size $M$ and $G[T]=rK_2$. Return a retained independent set of largest cardinality.

By Lemma~\ref{lem:smguess}, some list of guesses of length at most $k_0$ yields $T=B$, so the true MIS is among the retained candidates. The empty list covers the case $r=0$. No retained independent set can be larger than the true MIS; thus the largest is the desired solution. There are $\sum_{s=0}^{k_0}n^s=O(n^{k_0})$ possible lists of guesses for fixed $k_0$, and each propagation and check takes polynomial time. This gives the claimed $n^{O(k_0)}$ running time.
\end{proof}

\subsection{King's lattice: proof of Theorem~\ref{thm:king}}
For the King's lattice, let $\deg_G(v)$ denote the number of neighbors of vertex $v$ in $G$. The search is particularly simple: the set of vertices of degree four differs from the unique MIS in only a bounded number of vertices. We establish the geometric degree bound, convert it into a counting bound, and then enumerate the errors.

\begin{smlemma}[Degrees of MIS vertices]\label{lem:smkingdeg}
If $G\in\cG_{\rm Exp}(b,k_0)\cap\cG_{\rm King}$, then every vertex in its unique MIS $A$ satisfies
\begin{equation}
 \deg_G(a)\le4\qquad(a\in A).
 \label{eq:kingdegree}
\end{equation}
\end{smlemma}
\begin{proof}
The neighbors of $a$ are in $B$. Since $G[B]$ is a disjoint union of cliques, no three vertices of $B$ can induce a path of length two (two edges sharing a vertex, with no edge joining the other endpoints). The King's lattice has edges between distinct sites $(x,y)$ and $(x',y')$ with $\max(|x-x'|,|y-y'|)=1$; our graphs are induced subgraphs of this lattice. Relative to $a$ at $(0,0)$, the four axial neighbors are $(\pm1,0),(0,\pm1)$ and the four diagonal neighbors are $(\pm1,\pm1)$. Any three axial sites induce a path of length two, so at most two are present.

If no axial site is present, at most four diagonal sites can be present. If exactly one axial site is present, its two adjacent diagonal sites cannot both be present: they are nonadjacent to each other and would form an induced path through the axial site. Hence at most three diagonal sites remain. If two opposite axial sites are present, at most one of the two diagonals next to each axial site can be present, for the same reason. If two adjacent axial sites are present, any diagonal adjacent to exactly one of them forms an induced path with the two axial sites and is forbidden. At most two diagonals then remain. In all four cases, the total is at most four.
\end{proof}

\begin{smcorollary}[Number of larger blocks]\label{cor:smkingcount}
Define $s=\sum_{i=1}^{r}(m_i-2)$ and $k=M-r$. Then $s\le2k\le2k_0$. In particular, the number $r_3$ of triangle components of $G[B]$ is at most $2k_0$.
\end{smcorollary}
\begin{proof}
From the definition of $s$,
\begin{equation}
 |B|=2r+s=2M-2k+s.
\end{equation}
By Eq.~\eqref{eq:smhall}, every $u\in B$ has at least two neighbors in $A$. Let $e_{AB}$ be the number of edges between $A$ and $B$. Counting the same edges from both sides, using Lemma~\ref{lem:smkingdeg}, gives
\begin{equation}
 2|B|\le\sum_{u\in B}|N_A(\{u\})|=e_{AB}
 =\sum_{a\in A}\deg_G(a)\le4M.
 \label{eq:kingcount}
\end{equation}
Substituting the expression for $|B|$ gives $4M-4k+2s\le4M$, or $s\le2k$. Each triangle contributes one unit to $s$, so $r_3\le s$.
\end{proof}

\begin{smlemma}[Recovery from degrees]\label{lem:smkingdiff}
Under the same assumptions, let $D=\{v\in V:\deg_G(v)=4\}$. Then
\begin{equation}
 |A\triangle D|\le6k_0.
 \label{eq:kingdiff}
\end{equation}
\end{smlemma}
\begin{proof}
Introduce the nonnegative integer deficits
\begin{align}
 d_A&=\sum_{a\in A}(4-\deg_G(a))=4M-e_{AB},\\
 d_B&=\sum_{u\in B}(|N_A(\{u\})|-2)=e_{AB}-2|B|.
\end{align}
Adding them cancels the number of cross edges:
\begin{equation}
 d_A+d_B=4M-2|B|=4k-2s.
\end{equation}
Every $a\in A\setminus D$ has degree at most three and contributes at least one to $d_A$, so $|A\setminus D|\le d_A$.

For $u\in D\cap B$ belonging to a clique $K_{m_i}$,
\begin{equation}
 4=\deg_G(u)=m_i-1+|N_A(\{u\})|,\qquad |N_A(\{u\})|\ge2.
\end{equation}
There are only two possibilities: $m_i=2$ and $|N_A(\{u\})|=3$, or $m_i=3$ and $|N_A(\{u\})|=2$. Vertices of the first type each contribute one to $d_B$; those of the second type number at most $3r_3$. Thus
\begin{align}
 |A\triangle D|&=|A\setminus D|+|D\setminus A|\nonumber\\
 &\le d_A+d_B+3r_3\nonumber\\
 &\le4k-2s+3s=4k+s\le6k\le6k_0,
\end{align}
using Corollary~\ref{cor:smkingcount}.
\end{proof}

\begin{proof}[Proof of Theorem~\ref{thm:king}]
Compute $D$ directly from the degrees of the input graph. Enumerate all $X\subseteq V$ with $|X|\le6k_0$ and return a largest independent set among the candidates $D\triangle X$. Lemma~\ref{lem:smkingdiff} guarantees that the true MIS is one of these candidates. Their number is
\begin{equation}
 \sum_{s=0}^{6k_0}\binom ns=O(n^{6k_0})
\end{equation}
for fixed $k_0$; checking independence takes polynomial time. The bound on triangle components is Corollary~\ref{cor:smkingcount}. No lattice embedding coordinates are needed by the algorithm.
\end{proof}
\clearpage
\endgroup
\end{document}